\newcommand{\ib}[1]{\textbf{\textit{#1}}}
\documentclass[trackchanges]{aastex701}
\usepackage{amsmath}
\begin{document}

\title{Influences of the Hall effect on small-scale dynamos: from the shell-to-shell method to the coarse-graining method}

\author[orcid=0000-0002-8915-5636]{Bo Zeng}
\altaffiliation{These authors contributed equally to this work}
\affiliation{College of Science, National University of Defense Technology, Changsha 410073, China}
\email{zengbo16@nudt.edu.cn}  

\author[]{Zehao Chen}
\altaffiliation{These authors contributed equally to this work}
\affiliation{College of Science, National University of Defense Technology, Changsha 410073, China}
\email{chenzehao@nudt.edu.cn}  

\author[]{Ze Li}
\affiliation{College of Science, National University of Defense Technology, Changsha 410073, China}
\email{1354525694@qq.com}  

\author[]{Bihao Xu}
\affiliation{College of Science, National University of Defense Technology, Changsha 410073, China}
\email{bihaox@qq.com}  

\author[]{Ziqi Zhao}
\affiliation{College of Science, National University of Defense Technology, Changsha 410073, China}
\email{zhaoziqikey@outlook.com}  

\author[]{Hanghang Ma}
\affiliation{College of Science, National University of Defense Technology, Changsha 410073, China}
\email{2763814709@qq.com}  

\author[]{Guobo Zhang}
\affiliation{College of Science, National University of Defense Technology, Changsha 410073, China}
\email{zgb830@163.com}  

\author[]{Yanyun Ma}
\affiliation{School of Automation and Electronic Information, Xiangtan University, Xiangtan 411105, China}
\email{yanyunma@126.com}  

\author[]{Xiaohu Yang}
\altaffiliation{Author to whom correspondence should be addressed: xhyang@nudt.edu.cn}
\affiliation{College of Science, National University of Defense Technology, Changsha 410073, China}
\email{xhyang@nudt.edu.cn}  

\begin{abstract}
The small-scale dynamo offers a robust explanation for strong magnetic fields in astrophysical plasmas. The classical theory assumes single-fluid magnetohydrodynamics (MHD). However, at ion-skin-depth scales, electrons and ions decouple, and the Hall effect modifies dynamo action. While the shell-to-shell method has been widely used to study the Hall effect on small-scale dynamos, it does not clearly distinguish physical mechanisms such as spatial transport and cascade, which limits the ability to investigate the Hall effect on the turbulent dynamo. The coarse-graining method is another scale-by-scale analysis tool and provides this decomposition, addressing this limitation. In this work, we first derive and illustrate the similarities and differences between these two methods, and then use the coarse-graining method to analyze direct numerical simulation results of Hall-MHD turbulent dynamos. It is found that small Hall parameters have only a weak effect on the growth and saturation of the subsonic dynamo, whereas a Hall parameter of 0.1 significantly suppresses it. The Hall cascade is bidirectional, forward at sub-ion scales and inverse at larger scales, and tends to enhance dynamo action. The Hall spatial-transport term removes magnetic energy from regions of strong magnetic field-line stretching to regions of weak stretching, overwhelming the cascade enhancement and producing a net suppression. In supersonic turbulence, compressibility reshapes the velocity-field topology, but the same spatial-transport suppression mechanism operates on both the magnetic field-line stretching and compression terms. These results clarify the dual role of the Hall effect in small-scale dynamos.

\end{abstract}



\section{Introduction} 
Strong magnetic fields are ubiquitous in astrophysical bodies. Through various observational approaches, magnetic fields on the order of $\rm \mu G$ have been extensively measured \citep{carilliClusterMagneticFields2002, bonafedeComaClusterMagnetic2010, beckGALACTICMAGNETISMRecent1996a}, at which point the magnetic energy reaches a level of approximate equipartition with the kinetic energy, and the magnetic field exerts a significant influence on the fluid motion. In most astrophysical systems, it is widely believed that these fields originate from seed magnetic fields that are sustained and amplified through the turbulent dynamo mechanism. Under the condition of flux freezing, turbulence stretches and compresses the field lines of the seed field, thereby converting kinetic energy into magnetic energy. Within a few turbulent turnover times, the magnetic energy can be amplified to a level comparable to the turbulent kinetic energy, and saturation is subsequently achieved through the back-reaction of the Lorentz force. Since a large-scale dynamo theory also exists, the mechanism described above is also referred to as the small-scale dynamo. The small-scale dynamo theory also serves as the foundation for the large-scale dynamo; the present study concerns itself exclusively with the small-scale dynamo, hereinafter referred to generically as the turbulent dynamo.

The classical turbulent dynamo theory was extensively studied in the last century, and the associated numerical simulations have become fairly mature. Extensive explorations have been carried out on the growth rate \citep{schekochihinSpectraGrowthRates2002}, saturation \citep{schekochihinSaturatedStateNonlinear2004,setaSaturationMechanismFluctuation2020a}, Pm dependence \citep{schekochihinFluctuationDynamoTurbulent2007,warneckeNumericalEvidenceSmallscale2023a}, and the properties of supersonic turbulence \citep{federrathMachNumberDependence2011,federrathMagneticFieldAmplification2016,setaSeedMagneticFields2020,nagdeoFluctuationDynamosSupersonic2026} and seed magnetic fields \citep{setaSaturationMechanismFluctuation2021}. Experimental work has also been actively pursued, ranging from early liquid-metal droplet experiments \citep{gailitisDetectionFlowInduced2000,monchauxGenerationMagneticField2007} to more recent laser-plasma experiments \citep{tzeferacosLaboratoryEvidenceDynamo2018,rigbyImplementationFaradayRotation2018,bottTimeresolvedTurbulentDynamo2021,bottInsensitivityTurbulentLaserplasma2022}.

However, the classical turbulent dynamo theory rests upon the single-fluid assumption, which treats electrons and ions as moving together. When the plasma density under consideration is sufficiently low that the ion inertial scale $d_i$ approaches the characteristic scale of the system, decoupling between electrons and ions emerges, and the correction can be described by the Hall effect \citep{sadlerParameterSpaceMagnetization2021}. The newly added Hall term brings about a fundamental change in the physical picture: magnetic field lines are no longer frozen into the bulk ion fluid, but rather into the electron fluid ${\ib{u}}_e = {\ib{u}} - \varepsilon{\ib{j}}$, where $\varepsilon=d_i/L_0$ represents the Hall parameter. The process of stretching and folding magnetic field lines requires a correction via the Hall term. Low-density plasma conditions are prevalent in astrophysical bodies, and investigating the influence of the Hall effect on the small-scale dynamo is of considerable importance for refining the classical theory.

Early research about the influence of the Hall effect on dynamos focused primarily on large-scale dynamo action \citep{mininniDynamoActionMagnetohydrodynamics2003,mininniDirectSimulationsHelical2005,lingamHallCurrentEffects2016}, and only recently have small-scale dynamo studies emerged. \cite{gomezHallmagnetohydrodynamicSmallscaleDynamos2010} conducted the first systematic study of the effect of the Hall parameter $\varepsilon = d_i/L_0$ on the efficiency of the small-scale dynamo using three-dimensional DNS with random non-helical forcing, and found that its role is non-monotonic: a small $\varepsilon$ slightly enhances the dynamo efficiency, manifesting as faster exponential growth and a higher saturated magnetic-to-kinetic energy ratio; however, when $\varepsilon$ becomes too large, the saturation amplitude falls below that of the pure MHD case, indicating that the Hall effect turns suppressive. Their analysis points out that the physical origin of the suppression lies in the thickening of current sheets. The current sheet thickness transitions from the resistive dissipation scale in MHD to the ion inertial scale $d_i$ in Hall-MHD, and the thickened current sheets reduce the efficiency of small-scale dynamo. Another important finding is the backscatter of magnetic energy: magnetic energy generated at sub-ion scales is transported inversely to larger scales, a phenomenon absent in the pure MHD small-scale dynamo \citep{mininniEnergyTransferHallMHD2007}. \cite{halderContributionHallTerm2023} decomposed the Hall term into two physical channels: the $\ib{j}\to \ib{B}$ channel ($-\varepsilon\ib{B}{\ib{B}}:\nabla{\ib{j}}$, representing transfer from current to magnetic field) and the $\ib{B}\to \ib{B}$ channel ($-\varepsilon\ib{B}{\ib{j}}:\nabla{\ib{B}}$, representing local cascade among magnetic fields), and discovered that the nonlocal transfer of $\ib{j}\to \ib{B}$ is the dominant mechanism for sustaining large-scale magnetic energy.

Notably, studies of the Hall effect on turbulent dynamos have primarily employed the shell-to-shell method \citep{gomezHallmagnetohydrodynamicSmallscaleDynamos2010,halderContributionHallTerm2023}. This method decomposes physical quantities into Fourier-shell components and effectively describes cascade processes between different shells. Because it is formulated in terms of shell-integrated quantities, spatial transport terms disappear after integration and the pointwise spatial distribution of individual budget contributions is not retained; the Hall effect is therefore described by additionally introducing the current density field $\ib{j}$. The coarse-graining method offers a complementary alternative. \citet{manziniLocalEnergyTransfer2022a} derived the coarse-graining formulation for Hall-MHD and decomposed the Hall contribution into a spatial transport term and a cascade term. In this work, we apply that framework to the small-scale dynamo problem.

In summary, the Hall effect changes the advecting velocity in the induction equation from the ion velocity to the electron velocity, significantly affecting the turbulent dynamo. While previous small-scale Hall-MHD dynamo studies have mainly used the shell-to-shell method, this paper applies the coarse-graining method. We clarify the connection between the two methods at the level of volume-integrated budgets, further decompose the Hall spatial transport to identify the component associated with dynamo suppression, and extend the analysis to supersonic turbulence. The remainder of this paper is structured as follows. In Section 2, we introduce the principles of the shell-to-shell method and the coarse-graining method, highlighting their differences and connections in physical interpretation. In Section 3, we present the numerical simulation setup and analyze how the Hall effect influences the topology of turbulence and the efficiency of the turbulent dynamo. Section 4 examines the role of the Hall effect in supersonic turbulence. Section 5 summarizes the work and presents the complete conclusions.

\section{Shell-to-Shell Method and Coarse-Graining Method}
Although both the shell-to-shell method and the coarse-graining method have compressible formulations, for the sake of simplicity we consider incompressible turbulence here. Compressible turbulence introduces several additional terms, but the underlying principle remains entirely the same. Incorporating the Hall effect, the dimensionless momentum equation and magnetic field evolution equation can be expressed as follows:
\begin{equation}    
\begin{array}{rcl}
\rho \dfrac{{\partial \ib{u}}}{{\partial t}} =  - \rho \ib{u} \cdot \nabla \ib{u} + \ib{B} \cdot \nabla \ib{B} - \nabla \left( {p + \dfrac{{{B^2}}}{2}} \right) + \ib{F} + \rho\nu {\nabla ^2}\ib{u}\\
\dfrac{{\partial \ib{B}}}{{\partial t}} =  - \left( {\ib{u} - \varepsilon \ib{j}} \right) \cdot \nabla \ib{B} + \ib{B} \cdot \nabla \left( {\ib{u} - \varepsilon \ib{j}} \right) + \eta {\nabla ^2}\ib{B},
\label{BasicEq}
\end{array} 
\end{equation}
where each term is expressed in its dimensionless form with its most typical physical meaning, $\ib{F}$ denotes the external force, and, 
\begin{equation}    
\begin{array}{rcl}
\nu  = \dfrac{1}{\rm Re },\eta  = \dfrac{1}{\rm Rm },\varepsilon  = \dfrac{d_i}{L_0},
\end{array} 
\end{equation}
where $d_i$ is the ion inertial scale and $L_0$ is the system scale.

\subsection{Shell-to-Shell Method}
The shell-to-shell method appeared relatively early. This method separates variables at different scales directly in Fourier space, rendering its physical interpretation highly intuitive. \cite{domaradzkiLocalEnergyTransfer1990} first computed the energy transfer between band-pass-filtered shells as a combined quantity; this is the standard shell-to-shell (S2S) transfer. \cite{vermaStatisticalTheoryMagnetohydrodynamic2004} gave a comprehensive review of this framework, summarizing the mode-to-mode transfer formalism and the resulting energy fluxes and shell-to-shell transfer rates in MHD turbulence. In this theory the transfer between two modes is mediated by a third mode. The M2M formulation can be regarded as a refinement of the shell-to-shell method. It also assigns the mediating mode to shells and resolves energy transfer paths at the level of individual triads. The two formulations belong to the same theoretical framework. For brevity we refer to both collectively as the S2S method in the remainder of this paper. \cite{alexakisTurbulentCascadesTransfer2007} applied it to analyze the cascade and scale interactions in MHD turbulence, reporting the characteristic nonlocal transfer of kinetic energy to magnetic energy. \cite{halderContributionHallTerm2023} extended this method to Hall-MHD, carrying out a scale-by-scale decomposition of the Hall term in Fourier space.

The principle of the shell-to-shell method is as follows: in Fourier space, the domain is partitioned into a series of concentric annular regions, representing the Fourier modes within the interval $k_n \sim k_n + dk$, and the original physical field can be recovered through an inverse Fourier transform. For a physical quantity $a$, its $n$-th shell component is defined as:
\begin{equation}    
\begin{array}{rcl}
{a_n}({\ib{x}}) = \dfrac{1}{{{{(2\pi )}^d}}}\int {\left[ {{G_n}({\ib{k}})\int a ({\ib{x}}){e^{ - i{\ib{k}} \cdot {\ib{x}}}}d{\ib{x}}} \right]{e^{i{\ib{k}} \cdot {\ib{x}}}}d{\ib{k}}} ,
\end{array} 
\end{equation}
where $d$ denotes the dimension of the problem, and $G_n(\ib{k})$ is a mask function in Fourier space, which can be expressed as:
\begin{equation}   
{G_n}(\ib{k}) = \left\{ \begin{array}{l}
1,{\rm{  }}{k_n} < k < {k_{n + 1}}\\
0,{\rm{  others}}.
\end{array} \right.
\end{equation}

By taking the dot product of the momentum equation with the $n$-th shell velocity $\ib{u}_n(\ib{x})$ on both sides, and the dot product of the magnetic field evolution equation with the $n$-th shell magnetic field $\ib{B}_n(\ib{x})$ on both sides, together with the orthogonality between shells, one obtains the energy equations for each shell. Subsequently, integrating over the entire domain yields the following form:
\begin{equation}    
\begin{array}{rcl}
\begin{aligned}
\dfrac{{\partial E_n^u}}{{\partial t}} = &\int {d\tau } \left[ {\sum\limits_m {\left( { - \rho {\ib{u}_n} \cdot \ib{u} \cdot \nabla {\ib{u}_m} + {\ib{u}_n} \cdot \ib{B} \cdot \nabla {\ib{B}_m}} \right)} } \right]\\[3mm]
 &+ \int {d\tau } \left( {{\ib{u}_n} \cdot \ib{F} + {\ib{u}_n} \cdot \rho\nu {\nabla ^2}\ib{u}} \right)\\[3mm]
\dfrac{{\partial E_n^B}}{{\partial t}} = &\int {d\tau } \left[ {\sum\limits_m {\left( {{\ib{B}_n} \cdot \ib{B} \cdot \nabla {\ib{u}_m} - {\ib{B}_n} \cdot \ib{u} \cdot \nabla {\ib{B}_m}} \right)} } \right]\\[3mm]
&+ \int {d\tau } \left[ {\sum\limits_m {\left( { - \varepsilon {\ib{B}_n} \cdot \ib{B} \cdot \nabla {\ib{j}_m}+\varepsilon {\ib{B}_n} \cdot \ib{j} \cdot \nabla {\ib{B}_m}} \right)} } \right]\\[3mm]
& + \int {d\tau } \left(\eta {\ib{B}_n} \cdot {\nabla ^2}\ib{B} \right).
 \label{shelltoshell}
\end{aligned}
\end{array} 
\end{equation}

Most shell-to-shell studies consider incompressible turbulence, in which the density is usually set to unity to simplify the expressions. Here $\varepsilon$ is treated as a constant, so it is not Fourier-expanded together with $\ib{j}$ and can be factored out separately. Each term in the above equations carries a clear physical meaning. On the right-hand side of the kinetic energy equation, the first term is the nonlinear advective transfer term, and the second term is the Lorentz-force transfer term; the form of these two terms indicates that the energy is transferred from the $m$-th shell to the $n$-th shell via specific physical mechanisms. The third term is the momentum injection term, and the fourth term is the dissipation term; these two terms do not involve energy transfer between shells and thus require no further decomposition.

In the magnetic energy equation, the first term is the induction/stretching transfer term, and the second term is the advective transfer term; the third and fourth terms represent the corrections due to the Hall effect, and the fifth term is the Ohmic dissipation term, which likewise involves no energy transfer between shells. In the framework of the shell-to-shell method, the Hall effect is regarded as a correction to the fluid velocity: as the scale approaches the ion inertial scale, owing to electron–ion decoupling, the magnetic field lines are no longer frozen into the fluid motion but instead follow the electron motion, and the Hall effect provides a correction to flux freezing. The shell-to-shell method identifies two new energy cascade pathways induced by the Hall effect, $\ib{j}\to \ib{B}$ and $\ib{B}\to\ib{B}$, and constructs the current density field $\ib{j}$ to explain the resulting influence of the Hall effect \citep{halderContributionHallTerm2023}.

\cite{darEnergyTransferTwodimensional2001} further refined this framework by resolving the energy transfer between individual Fourier modes, with the third mode of each triad acting as an explicit mediator. Taking the magnetic energy equation as an example, the Fourier-space form of Eq. (\ref{shelltoshell}) can be written as \citep{halderContributionHallTerm2023, halderLocalNonlocalEnergy2026},
\begin{equation}    
\begin{array}{rcl}
\dfrac{{\partial E_n^b(\ib{k})}}{{\partial t}} = T_{n,m}^{b,b} + T_{n,m}^{b,u} + H_{n,m}^{b,b} + H_{n,m}^{b,j} + {Q_n},
\label{eq6}
\end{array} 
\end{equation}
where, 
\begin{equation}    
\begin{array}{rcl}
\begin{aligned}
\left| {T_{n,m}^{x,y}} \right| &= \int {\int {\sum\limits_{{\left| \ib{k} \right| \in n}} {\sum\limits_{{\left| \ib{p} \right| \in m}} {\Im \left[ {\left( {\ib{p} \cdot {\ib{z}_\ib{q}}} \right)\left( {{\ib{y}_\ib{p}} \cdot {\ib{x}_\ib{k}}} \right)} \right]} } {\rm{d}}\ib{p}{\rm{d}}\ib{q}} } \\
 &= \int {\int {\sum\limits_{{\left| \ib{k} \right| \in n}} {\sum\limits_{{\left| \ib{p} \right| \in m}} {{\ib{x}_\ib{k}}} }  \cdot {\ib{z}_\ib{q}} \cdot \nabla {\ib{y}_\ib{p}}{\rm{d}}\ib{p}{\rm{d}}\ib{q}} } ,
\end{aligned}
\end{array} 
\end{equation}
where $\ib{k}+\ib{p}+\ib{q}=0$, and the other terms carry the same physical meanings as before; $H$ shares the same physical interpretation as $T$, except that it represents the Hall-term interaction. Heat maps of the triad transfer are typically used to assess whether the cascade is local, that is, whether the triads $\ib{k},\ib{p},\ib{q}$ are local ($k\approx p\approx q$) or nonlocal (others). 

Another use of the shell-to-shell method is the flux formulation, in which, for a given $k_0$, only two shells are defined: large-scale quantities (subscript $<$) and small-scale quantities (subscript $>$). Without presenting the detailed derivation, we give a brief illustration. Taking $T_{n,m}^{b,b}$ as an example, the corresponding flux terms can be written as $\Pi_{b<}^{b>}$ and $\Pi_{b<}^{b<}$, representing the transfer of magnetic energy from large to small scales and from large to large scales, respectively. The former is the cross-scale cascade term, while the latter is the same-scale energy transfer term.

In summary, the shell-to-shell method focuses on energy transfer between different Fourier shells and has two main applications. The first analyzes energy transfer among different shells, often visualized with heat maps, primarily to investigate cascade locality. The second groups the shells into large- and small-scale components relative to a fixed $k_0$, enabling the study of the macroscopic cascade process and the scale-by-scale distribution of cascade terms.

\subsection{Coarse-graining Method}
The coarse-graining method is grounded in established techniques from partial differential equations and distribution theory. \cite{eyinkLocalEnergyFlux1995, eyinkLocalityTurbulentCascades2005} later developed the mathematical formalism to analyze the fundamental physics of scale coupling in turbulent systems. \cite{aluieScaleLocalityMagnetohydrodynamic2010} were the first to rigorously prove the scale locality of the total energy cascade in MHD turbulence using the coarse-graining method. \cite{aluieCoarsegrainedIncompressibleMagnetohydrodynamics2017} systematically established the complete theoretical framework for the coarse-graining dynamics of incompressible MHD turbulence. The method has since been extended to a variety of complex systems, including compressible MHD turbulence \citep{aluieCompressibleTurbulenceCascade2011,aluieScaleDecompositionCompressible2013,yangEnergyCascadeIts2016,zengScaleDecompositionEnergy2026} and kinetic plasmas \citep{yangEnergyTransferPressure2017a,zhaoOnsetInverseMagnetic2021a}, among others. For compressible Hall-MHD, \cite{manziniLocalEnergyTransfer2022a} also developed a coarse-graining formulation, in which the Hall effect contributions are decomposed into a spatial transport term and a cascade term.

The principle of the coarse-graining method is to convolve a physical quantity with a filter kernel, thereby obtaining a coarse-grained physical quantity:
\begin{equation}    
\begin{array}{rcl}
\begin{aligned}
{\bar a_l}(\ib{x}) = \int {a(\ib{r}){G_l}(\ib{r} - \ib{x}){\rm{d}}\tau } .
\label{CGMethod}
\end{aligned}
\end{array} 
\end{equation}

There are various forms of the filter kernel, such as sharp-spectral, top-hat, and Gaussian, among others. \cite{alexakisLocalFluxesMagnetohydrodynamic2022} compared these filter kernels and concluded that the Gaussian filter kernel is more physically sound when dealing with fluxes. By directly applying the coarse-graining procedure to the momentum equation and the magnetic field evolution equation, and then multiplying both sides by the coarse-grained velocity and the coarse-grained magnetic field, respectively, one obtains the large-scale kinetic energy equation and the large-scale magnetic energy equation \citep{manziniLocalEnergyTransfer2022a}:
\begin{equation}    
\begin{array}{l}
\dfrac{{\partial E_l^u}}{{\partial t}} + \nabla  \cdot \ib{J}_l^u =  - \Pi _l^u - {T_l} - D_l^u\\[3mm]
\dfrac{{\partial E_l^B}}{{\partial t}} + \nabla  \cdot \ib{J}_l^B =  - \Pi _l^B + {T_l} - D_l^B,
\label{eq9}
\end{array}
\end{equation}
where $E_l^u$ and $E_l^B$ denote the large-scale kinetic energy and magnetic energy, respectively, expressed as $E_l^u = \Bar{\rho}\Bar{u}^2/2$, $E_l^B = \Bar{B}^2/2$, and $\ib{J}_l^u$ and $\ib{J}_l^B$ represent the spatial transport of kinetic energy and magnetic energy, whose expressions are,
\begin{equation}    
\begin{array}{l}
\ib{J}_l^u = \left( {E_l^u + \Bar{p} + \dfrac{{\Bar{B}}^2}{2}} \right)\Bar{\ib{u}} + \left(\Bar{\rho}\Bar{\tau}^{uu}-\Bar{\tau}^{BB} \right)\cdot\Bar{\ib{u}} - \left( {\Bar{\ib{B}} \cdot \Bar{\ib{u}}} \right){\Bar{\ib{B}}} + \dfrac{{\overline {{B^2}}  - {\Bar{B}}^2}}{2}\Bar{\ib{u}}-\Bar{\rho}\nu\nabla\dfrac{u^2}{2}\\
\ib{J}_l^B = E_l^B\Bar{\ib{u}}_{\rm{eff}} - \Bar{\epsilon}\times \Bar{\ib{B}} + \left( {\varepsilon\Bar{\ib{j}} \times \Bar{\ib{B}}} \right) \times \Bar{\ib{B}} - \eta \nabla E_l^B, 
\end{array}
\end{equation}
where $\varepsilon$ is treated as a constant, as explained following Eq. (\ref{shelltoshell}), and need not be Fourier-transformed together with $\ib{j}$,
\begin{equation}
\begin{array}{c}
\ib{u}_{\rm eff}=\ib{u}-\varepsilon\ib{j}\\
\bar{\epsilon}  = {\bar{\epsilon} _{MHD}} + {\bar{\epsilon} _{Hall}} = \overline {{\ib{u}_{{\rm{eff}}}} \times \ib{B}}  - \bar{\ib{u}}_{{\rm{eff}}} \times \bar{\ib{B}}.
\end{array}
\end{equation}

Note that $\ib{u}_{\rm eff}$ is the electron velocity $\ib{u}_e$ introduced in Section 1; the two notations are used interchangeably in what follows.

Under periodic boundary conditions, the volume integral of the spatial-transport term vanishes, and this contribution is generally not considered in scale-by-scale analyses. $\Pi_l^u$ and $\Pi_l^B$ are the kinetic-energy and magnetic-energy cascade terms, respectively, whose expressions are:
\begin{equation}
\begin{array}{l}
  \Pi _l^u = \left( { - \bar{ \rho} {{\bar{ \tau} }^{uu}} + {{\bar{ \tau} }^{BB}} - \dfrac{{\overline {{B^2}}  - {{\bar{ B}}^2}}}{2}} \right): \nabla \bar{\ib{u}} \hfill \\
  \Pi _l^B =  - \bar{\epsilon}  \cdot \left( {\nabla  \times \bar{\ib{B}}} \right), 
\end{array}
\end{equation}
where, 
\begin{equation}
\begin{array}{l}
\bar \tau^{uu} = \overline {\ib{u}\ib{u}}  - \bar{\ib{u}}\bar{\ib{u}}\\
\bar \tau^{BB} = \overline {\ib{B}\ib{B}}  - \bar{\ib{B}}\bar{\ib{B}}.
\end{array}
\end{equation}

The term $\Bar{\epsilon}$ represents the electromotive force induced by turbulent motion. $T_l = \bar{\ib{B}}\bar{\ib{B}} : \nabla\bar{\ib{u}}$ represents magnetic field-line stretching, which converts the turbulent kinetic energy into the magnetic energy and constitutes the primary pathway of magnetic energy growth in the turbulent dynamo mechanism. $D_l^u = \bar{\rho}\nu|\nabla\bar{\ib{u}}|^2$ is the viscous dissipation term, and $D_l^B = \eta|\nabla\bar{\ib{B}}|^2$ is the Ohmic dissipation term. The coarse-graining method does not strictly require periodic boundary conditions and yields detailed spatial distributions of physical quantities. 

\subsection{Similarities and Differences Between the Two Methods}
According to the convolution theorem, a connection can be established between $\bar{a}_l(\ib{x})$ in the coarse-graining method and $a_n(\ib{x})$ in the shell-to-shell method. Applying a Fourier transform to both sides of Eq. (\ref{CGMethod}) yields:
\begin{equation}
\begin{array}{l}
{\hat{\bar{a}}_l}(\ib{k}) = \hat a(\ib{k}){\hat G_l}(\ib{k}).
\end{array}
\end{equation}

Regardless of the specific form of the filter kernel $G_l(\ib{r}-\ib{x})$, its Fourier transform $\hat{G}_l(\ib{k})$ will always be a low-pass filter in Fourier space. In the case of a sharp-spectral filter kernel, we have:
\begin{equation}
\begin{array}{l}
{\hat{G}_l}(\ib{k}) = \sum\limits_n^{{k_n} < 2\pi /l} {{G_n}(\ib{k})}  = \left\{ \begin{array}{l}
1,{\rm{  }}k < 2\pi /l\\
0,{\rm{  others}}
\end{array} \right.
\end{array}
\end{equation}

In the flux formulation of the shell-to-shell method, a physical quantity is partitioned at a given scale $l$ into a large-scale component $a_{<}(\ib{x})$ and a small-scale component $a_{>}(\ib{x})$. A derivation analogous to that of the coarse-graining method can then be obtained:
\begin{equation}
\begin{array}{l}
{a_ < }(\ib{x}) = \sum\limits_n^{{k_n} < 2\pi /l} {{a_n}(\ib{x})} \\
{a_ > }(\ib{x}) = \sum\limits_n^{{k_n} > 2\pi /l} {{a_n}(\ib{x})} ,
\end{array}
\end{equation}
thus, one can establish the relationship between the coarse-graining method and the shell-to-shell method, 
\begin{equation}
\begin{array}{l}
{{\bar a}_l}(\ib{x}) = {a_ < }(\ib{x})\\
a - {{\bar a}_l}(\ib{x}) = {a_ > }(\ib{x}),
\end{array}
\end{equation}
when the coarse-graining method employs a sharp-spectral filter kernel, the above relation holds exactly.

With this relation established, we can follow the derivation strategy of the shell-to-shell method to obtain a volume-integrated budget in the coarse-graining framework. Because the shell-to-shell method does not retain pointwise spatial information, the full pointwise coarse-graining equations cannot be recovered by this route. We illustrate this procedure using the magnetic induction equation. Taking the dot product of both sides of the magnetic field evolution equation in Eq. (\ref{BasicEq}) with $\ib{B}_<$ and integrating the resulting equation over the domain yields:
\begin{equation}
\begin{array}{l}
\begin{gathered}
\begin{aligned}
  \int\dfrac{{\partial E_ < ^B}}{{\partial t}} \mathrm{d}\tau &= \int\left[{\ib{B}_ < } \cdot \ib{B} \cdot \nabla \left( {\ib{u} - \varepsilon \ib{j}} \right)\right] \mathrm{d}\tau\\ 
   &- \int\left[{\ib{B}_ < } \cdot \left( {\ib{u} - \varepsilon \ib{j}} \right) \cdot \nabla \ib{B}\right] \mathrm{d}\tau + \int\left[\eta {\ib{B}_ < } \cdot {\nabla ^2}\ib{B}\right] \mathrm{d}\tau.
\end{aligned}
\end{gathered} 
\end{array}
\end{equation}

In fact, $a = a_{>} + a_{<}$; retaining all large-scale components and attributing all terms involving small-scale components to the cascade term, the above equation can be recast as:
\begin{equation}
\begin{array}{l}
\begin{aligned}
  \int\dfrac{{\partial E_ < ^B}}{{\partial t}} \mathrm{d}\tau =& - \int\Pi _l^B\mathrm{d}\tau + \int{\ib{B}_ < }{\ib{B}_ < }:\nabla {\ib{u}_ < }\mathrm{d}\tau - \int\varepsilon{\ib{B}_ < }{\ib{B}_ < }:\nabla \ib{j}_ < \mathrm{d}\tau  \\
  &- \int{\ib{B}_ < }{\ib{u}_ < } : \nabla {\ib{B}_ < }\mathrm{d}\tau  + \int\varepsilon{\ib{B}_ < }\ib{j}_< : \nabla{\ib{B}_ < }\mathrm{d}\tau + \int\left[\eta {\ib{B}_ < } \cdot {\nabla ^2}\ib{B}_<\right]\mathrm{d}\tau, 
\label{eq19}
\end{aligned}
\end{array}
\end{equation}
where $\Pi_l^{B}$ collects all contributions involving small-scale components. It plays the same role as the magnetic energy cascade term in the coarse-graining method, but the two expressions are not pointwise identical. Importantly, despite this pointwise difference, their volume integrals are equal for the sharp-spectral filter. This integral equality follows from the self-adjointness $\int a \cdot \bar{b}d\tau = \int \bar{a} \cdot bd\tau$, and idempotency of the filter $\overline{\overline{a}}=\bar{a}$.

We next consider the third term on the right-hand side of the above equation, namely the Hall correction to the field-line stretching term, 
\begin{equation}
\begin{array}{l}
\begin{aligned}
   - \varepsilon \ib{B}_< \ib{B}_< : \nabla \ib{j}_< &=  - \varepsilon \dfrac{{\partial {B_{<i}}{B_{<j}}{j_{<i}}}}{{\partial {x_j}}} + \varepsilon {j_{<i}}{B_{<j}}\dfrac{{\partial {B_{<i}}}}{{\partial {x_j}}} \\ 
   &=  - \nabla  \cdot \left[ {\varepsilon (\ib{B}_< \cdot \ib{j}_<)\ib{B}_< - \dfrac{1}{2}\varepsilon{B_<^2}\ib{j}_<} \right] - \varepsilon\ib{j}_< \cdot \left[ {\ib{B}_< \times \left( {\nabla  \times \ib{B}_<} \right)} \right]\\
   &=- \nabla  \cdot \left[ {\varepsilon (\ib{B}_< \cdot \ib{j}_<)\ib{B}_< - \dfrac{1}{2}\varepsilon{B_<^2}\ib{j}_<} \right],
\label{eq20}
\end{aligned}
\end{array}
\end{equation}
the term on the right-hand side of the above equation is a divergence term, representing spatial transport. It can be seen that the Hall correction to the magnetic field-line stretching term manifests solely as spatial transport; it neither dissipates magnetic energy nor contributes to field-line stretching, but merely redistributes magnetic energy in space. The other Hall correction term can likewise be brought into a complete divergence form through further derivation, 
\begin{equation}
\begin{aligned}
\varepsilon\ib{B}_<\ib{j}_<:\nabla\ib{B}_<=\nabla\cdot(E_<^B\varepsilon\ib{j}_<).
\label{eq21}
\end{aligned}
\end{equation}

The present derivation shows that the Hall effect contributes not only to the cascade term $\Pi_l^B$ but also to spatial transport through two pure-divergence terms, given by Eqs. (\ref{eq20}) and (\ref{eq21}), respectively. In the standard shell-to-shell method, however, the Hall contribution is described in terms of two additional cascade channels, $\ib{j}\to\ib{B}$ and $\ib{B}\to\ib{B}$. This reflects an important distinction between the coarse-graining and shell-to-shell methods: the latter focuses on integrated statistics of the cascade term, whereas the former can resolve the pointwise distributions of additional effects at large scales, such as spatial transport, magnetic energy production, and magnetic energy dissipation.

For the remaining terms, we follow the derivation strategy of the coarse-graining method and obtain
\begin{equation}
\begin{aligned}
  &\int\dfrac{{\partial E_ < ^B}}{{\partial t}} \mathrm{d}\tau + \int\nabla\cdot\left[E_<^B \ib{u}_{\rm eff, <} -\epsilon_<\times\ib{B}_< + (\varepsilon\ib{j}_<\times\ib{B}_<)\times\ib{B}_<-\eta\nabla E_<^B\right]\mathrm{d}\tau \\
  =& - \int\Pi _l^B\mathrm{d}\tau + \int{\ib{B}_ < }{\ib{B}_ < }:\nabla {\ib{u}_ < }\mathrm{d}\tau - \int\eta\left| \nabla\ib{B}_<\right|^2 \mathrm{d}\tau, 
  \label{eq22}
\end{aligned}
\end{equation}
where
\begin{equation}
\begin{aligned}
  \epsilon_<=\ib{u}\times\ib{B} - \ib{u}_<\times\ib{B}_<, 
\end{aligned}
\end{equation}
which appears to differ from the form in the coarse-graining method, $\Bar{\epsilon}=(\ib{u}\times\ib{B})_< - \ib{u}_<\times\ib{B}_<$. The two forms are nevertheless identical once integrating over the domain.

In the above derivation, we have also used the following identity:
\begin{equation}
\begin{aligned}
  \varepsilon(\ib{B}_<\cdot\ib{j}_<)\ib{B}_<-\dfrac{1}{2}\varepsilon B_<^2\ib{j}_<-\dfrac{1}{2}\varepsilon B_<^2\ib{j}_<=\varepsilon(\ib{j}_<\times\ib{B}_<)\times\ib{B}_<.
\end{aligned}
\end{equation}

It is worth noting that a subtle distinction arises when Eq. (\ref{eq22}) is compared with the flux formulation based on the shell-to-shell method. Specifically, taking the field-line-stretching term as an example, its total contribution in the flux analysis can be written as $\int\ib{B}_<\ib{B}:\nabla\ib{u}_<\,\mathrm{d}\tau$ \citep{halderLocalNonlocalEnergy2026}, whereas in the coarse-graining method, the volume integral of the field-line-stretching contribution takes the equivalent form $\int\ib{B}_<\ib{B}_<:\nabla\ib{u}_<\,\mathrm{d}\tau$. The remaining contribution, $\int\ib{B}_<\ib{B}_>:\nabla\ib{u}_<\,\mathrm{d}\tau$, is therefore included in the field-line-stretching term in the shell-to-shell flux formulation but in the cascade term in the coarse-graining method.

The above derivation demonstrates that a form equivalent to the volume-integrated coarse-grained equation can be derived by following the line of reasoning of the shell-to-shell method. The reverse direction is even more direct. We adopt the spherical-shell filter kernel, defined as the difference of two filter kernels at adjacent scales, $G_l^{\mathrm{shell}}(\ib{x}) = G_{l(n)}(\ib{x}) - G_{l(n+1)}(\ib{x})$. Filtering the magnetic field evolution equation with this kernel, taking the dot product with $\ib{B}_n$, and integrating over the domain then yields exactly the standard shell-to-shell equation (\ref{shelltoshell}). This derivation uses the self-adjointness and idempotency of the sharp-spectral filter, namely, $\int a \cdot \bar{b}\,\mathrm{d}\tau = \int \bar{a} \cdot b\,\mathrm{d}\tau$ and $\overline{\overline{a}}=\bar{a}$. This establishes the reverse connection between the two derivation strategies at the level of volume-integrated energy budgets.

In summary, the derivation strategies of the two methods can be related in both directions. Nevertheless, there are clear differences between the two methods. First, the coarse-graining method provides pointwise spatial distributions of large-scale quantities, whereas the shell-to-shell method provides only shell-integrated statistical information on energy transfer between Fourier shells. Second, the coarse-graining method provides a more detailed decomposition of the energy budget, clearly separating spatial transport, field-line stretching, and cascade contributions, whereas the shell-to-shell method focuses primarily on the cascade contribution. The treatment of the Hall effect provides a representative example of this distinction: the shell-to-shell method introduces the current density field $\ib{j}$ and describes the Hall effect through two additional cascade channels, $\ib{j}\to\ib{B}$ and $\ib{B}\to\ib{B}$, whereas the coarse-graining method decomposes the Hall contribution into a correction to the cascade term and a correction to the large-scale spatial transport term. Third, the coarse-graining method allows different filter kernels for different purposes: for flux studies, a Gaussian filter is preferable \citep{alexakisLocalFluxesMagnetohydrodynamic2022}, while for heat-map-like analyses analogous to the shell-to-shell method, a sharp-spectral filter is more appropriate. Finally, the shell-to-shell method relies on Fourier analysis and requires periodic boundary conditions, whereas the coarse-graining method does not impose this restriction, making it applicable to a wider range of systems. Other minor differences, such as the classification of the $\int\ib{B}_<\ib{B}_>:\nabla\ib{u}_<\,\mathrm{d}\tau$ term discussed above, are not elaborated here. Previous studies of the Hall effect on small-scale dynamos have focused primarily on the cascade term \citep{gomezHallmagnetohydrodynamicSmallscaleDynamos2010,halderContributionHallTerm2023}. The present work aims to offer a different perspective, and the subsequent analysis is therefore conducted within the coarse-graining framework.

\section{Subsonic Simulation Results}
\subsection{Simulation Settings}
The simulations were performed using Athena++ \citep{stoneAthenaAdaptiveMesh2020}. Athena++ is a next-generation open-source astrophysical MHD code that supports adaptive mesh refinement (AMR), curvilinear coordinates, and high-order time integration. Building upon its predecessor Athena \citep{stoneAthenaNewCode2008}, it incorporates a generalized equation of state and a super-time-stepping algorithm for diffusive terms. The Hall-MHD module was implemented following the approach of \cite{iwasakiComparativeAnalysisHall2025}. The present work employs a uniform grid without enabling AMR. Time integration uses a second-order Runge–Kutta method (RK2), spatial reconstruction adopts the piecewise linear method (PLM), and the constrained transport (CT) scheme ensures a divergence-free magnetic field. 

The simulations are initialized with a uniform seed magnetic field of $1\times10^{-3}$ in the $z$-direction, a stationary velocity field $\ib{u}=0$, and a uniform density $\rho=1$. The ideal gas equation of state is adopted with an adiabatic index $\gamma=5/3$. Turbulence is driven by an Ornstein–Uhlenbeck (OU) stochastic process \citep{eswaranExaminationForcingDirect1988} to maintain a root-mean-square velocity of $u_{\mathrm{rms}}=1$. The OU forcing uses a purely solenoidal component ($\nabla\cdot\ib{f}=0$) and is injected over wavenumbers $k = 2\pi/L$ to $6\pi/L$, with the injection power slowly adjusted to keep $u_{\mathrm{rms}}$ as nearly constant as possible. A cooling function is included to maintain the system temperature near a preset value, so that the sound speed $c_s$ remains constant throughout the simulation; the turbulent Mach number $\mathcal{M}=u_{\mathrm{rms}}/c_s$ can then be tuned by varying $c_s$. The kinematic viscosity $\nu$ and magnetic diffusivity $\eta$ are both set to $3.125\times10^{-4}$, corresponding to a fluid Reynolds number $\mathrm{Re} = u_{\mathrm{rms}}l_{\mathrm{turb}}/\nu \approx 1600$ and a magnetic Reynolds number $\mathrm{Rm} = u_{\mathrm{rms}}l_{\mathrm{turb}}/\eta \approx 1600$, where $l_{\mathrm{turb}}$ is the turbulent driving scale, taken here as $L/2$. 

A hyper-resistivity model with a coefficient of $0.03$ is employed to suppress small-scale numerical noise; see \cite{iwasakiComparativeAnalysisHall2025} for its explicit formulation. The Hall parameter is set to $\varepsilon = 0, 0.01, 0.05, 0.1$, covering a parameter scan from weak to strong Hall effect. Simulations are performed at Mach numbers of $0.2$ and $2$ to compare subsonic and supersonic regimes. The computational domain is a periodic cube of size $1^3$ with a grid resolution of $256^3$. The simulation parameters are summarized in Tab. \ref{tab1}.

\begin{deluxetable*}{ccccc}
\tablewidth{0pt}
\tablecaption{Simulation parameters and key diagnostics. The growth rate $\Gamma$ and saturation energy ratio $E_b/E_k$ are given with $\pm$ standard deviation (SD). \label{tab1}}
\tablehead{
\colhead{Simulation Name} & \colhead{$\mathcal{M}$} & \colhead{$\varepsilon$} & \colhead{$\Gamma$} & \colhead{$E_b/E_k$}
}
\startdata                 
M0.2H0            & 0.2 & 0             & 0.4811 ± 0.0179 & (24.01 ± 0.78)\% \\
M0.2H0.01         & 0.2 & 0.01          & 0.4441 ± 0.0160 & (27.04 ± 0.39)\% \\
M0.2H0.05         & 0.2 & 0.05          & 0.4776 ± 0.0171 & (27.87 ± 0.50)\% \\
M0.2H0.1          & 0.2 & 0.1           & 0.4298 ± 0.0101 & (13.93 ± 0.24)\% \\
M2H0              & 2   & 0             & 0.3621 ± 0.0082 & (7.98 ± 0.41)\%  \\
M2H0.01           & 2   & 0.01          & 0.3150 ± 0.0132 & (4.14 ± 0.05)\%  \\
M2H0.05           & 2   & 0.05          & 0.3272 ± 0.0117 & (3.06 ± 0.10)\% \\
\enddata
\end{deluxetable*}

\subsection{Energy Evolution and Energy Spectra}
\begin{figure}
\centering
\includegraphics[width=0.5\textwidth]{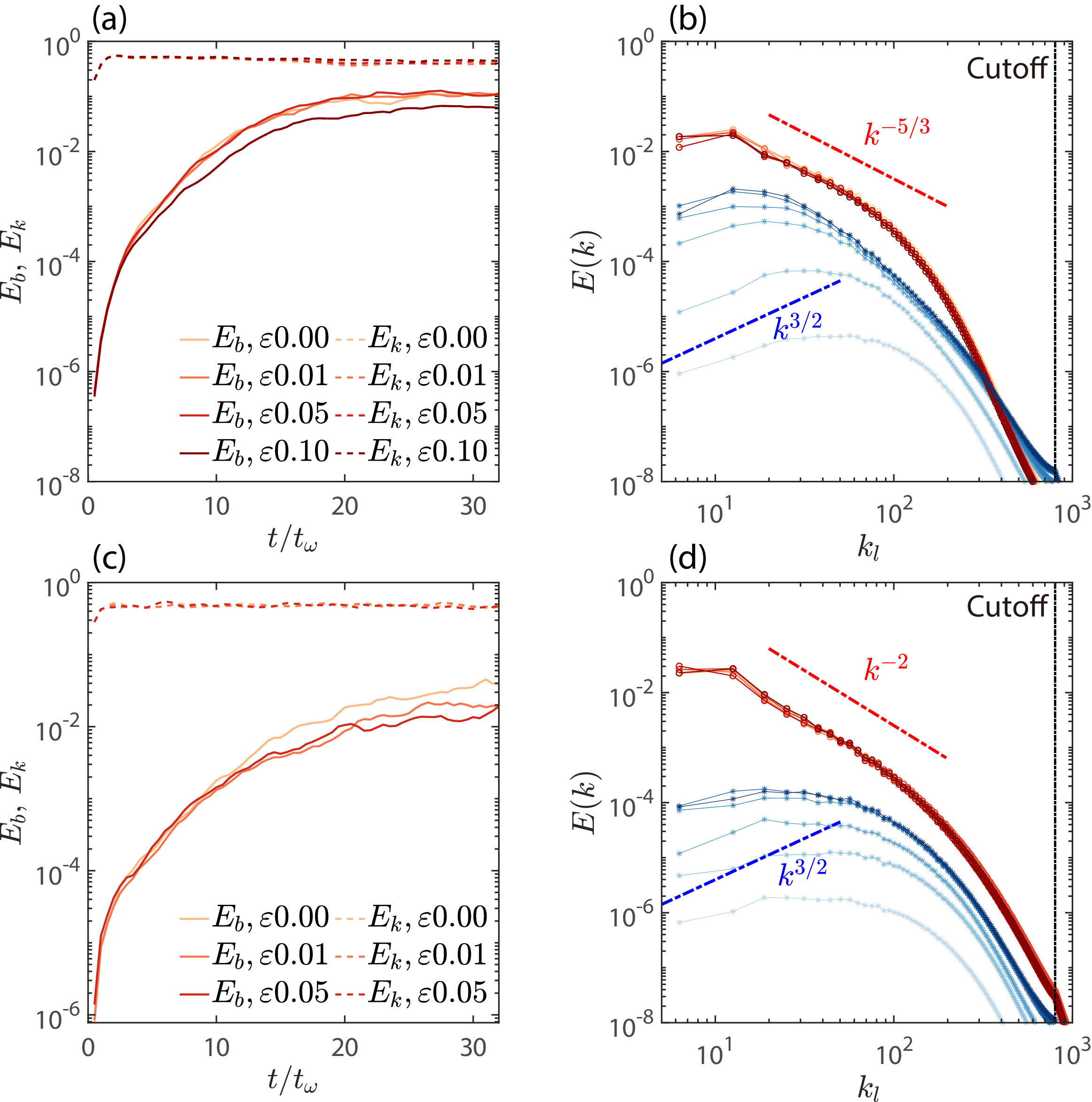}
\caption{(a) Energy evolution for the subsonic cases. (b) Evolution of the kinetic and magnetic energy spectra for the run M0.2H0.1, where darker colors correspond to later times, and the darkest color represents $t/t_\omega=30$, i.e., the saturation stage. (c) and (d) show the corresponding supersonic results, where (d) corresponds to the M2H0.05 case.
\label{fig1}}
\end{figure}

The energy evolution and energy spectra of the simulation are shown in Fig. \ref{fig1}. In the kinematic stage, the magnetic energy grows exponentially as $E_b = E_{b0}\exp(\Gamma t/t_\omega)$, where $t_\omega = l_{\mathrm{turb}}/u_{\mathrm{rms}}=0.5$ is the turnover time. The growth rate $\Gamma$ is then obtained from a linear fit to $\ln E_b$ against $t/t_\omega$ over the kinematic stage of each run. The resulting growth rates and saturation energy ratios are summarized in Tab. \ref{tab1}. From Fig. \ref{fig1}(a), it can be seen that the kinetic energy is maintained around 0.5, i.e., $u_{\mathrm{rms}} \sim 1$. When the Hall parameter is below 0.1, the growth rates of the turbulent dynamo are relatively close, with values around 0.48, 0.44, and 0.48, respectively, and the saturated magnetic-to-kinetic energy ratio remains nearly unchanged, at around 24\%, 27\%, and 28\%. However, at a Hall parameter of 0.1, the turbulent dynamo is significantly suppressed: the growth rate decreases to around 0.43 and the saturated magnetic energy fraction drops markedly to around 14\%, a trend consistent with the results of \cite{gomezHallmagnetohydrodynamicSmallscaleDynamos2010}. Panel (b) shows the kinetic and magnetic energy spectra, where the classical Kolmogorov $-5/3$ kinetic energy spectrum \citep{frischTurbulenceLegacyKolmogorov1995} and the Kazantsev $3/2$ magnetic energy spectrum \citep{kazantsevEnhancementMagneticField1968} are clearly visible. Darker colors correspond to later times. The kinetic energy spectra are seen to nearly coincide, while the magnetic energy spectrum gradually increases and eventually saturates and stabilizes upon reaching a certain fraction of the kinetic energy. At small scales, the magnetic energy even exceeds the kinetic energy, and a certain accumulation of magnetic energy is observed near the cutoff scale, which is caused by Hall whistler waves. As the magnetic energy spectrum grows, its peak shifts toward larger scales, gradually increasing the characteristic current sheet thickness and suppressing the dynamo efficiency until saturation is reached.

Panels (c) and (d) present the results for supersonic turbulence. The supersonic turbulent dynamo is markedly less efficient than its subsonic counterpart, and both the growth rate and the saturated magnetic energy fraction decline to some extent with increasing Hall parameter, as listed in Tab. \ref{tab1}. The energy spectra are similar to those of the subsonic case: the kinetic energy spectrum follows the Burgers $-2$ spectrum \citep{jengStatisticalInitialvalueProblem1966}, while the trend of the magnetic energy spectrum relative to the $3/2$ spectrum is less robust, because the Kazantsev theory is derived on the basis of incompressible turbulence.

\subsection{Scale-by-Scale Energy Transfer}
The preceding derivation employed the sharp-spectral filter; however, the Gaussian filter kernel offers greater advantages when studying flux-related problems, and therefore all subsequent analyses adopt the Gaussian filter kernel. The coarse-graining formulation for incompressible turbulence was derived above. The full coarse-graining formulation for compressible Hall-MHD can be expressed as follows, 
\begin{equation}
\begin{aligned}
  \dfrac{{\partial E_l^u}}{{\partial t}} + \nabla  \cdot \ib{J}_l^u &=  - \Pi _l^u - \Lambda _l^u - {T_{1,l}} - {T_{2,l}} - {\Phi _l} - D_l^u \hfill \\
  \dfrac{{\partial E_l^B}}{{\partial t}} + \nabla  \cdot \left( {\ib{J}_l^B + \ib{J}_l^{B,Hall}} \right) &=  - \left( {\Pi _l^B + \Pi _l^{B,Hall}} \right) + {T_{1,l}} + {T_{2,l}} - D_l^B - D_l^H, 
\label{eq24}
\end{aligned}
\end{equation}
where $\widetilde{u} = \overline{\rho u} / \bar{\rho}$ is the Favre-filtered velocity. $\ib{J}_l^u$ is the spatial transport term of kinetic energy; $\Pi_l^u$ and $\Lambda_l^u$ are the deformation work and the baroclinic work, respectively, corresponding to the cascade term in incompressible turbulence and the cascade term in compressible turbulence. $\Phi_l$ is the pressure-dilatation work, which exists only in compressible turbulence, and $D_l^u$ is the viscous work. Their detailed expressions can be found in the literature \citep{yangEnergyCascadeIts2016,manziniLocalEnergyTransfer2022a}. The additional hyper-resistive contribution is defined as $D_l^H=\bar{\ib{B}}\cdot\nabla\times(\overline{\eta_H\nabla^2\ib{j}})$. It is not separated further in spatial-transport and dissipative contributions, since this decomposition is not central to the present analysis. The effects of hyper-resistivity are discussed in Appendix A.

We focus our attention on the magnetic-energy-related terms. $\ib{J}_l^B$ and $\ib{J}_l^{B,\mathrm{Hall}}$ are the MHD magnetic energy spatial transport term and the Hall magnetic energy spatial transport term, respectively, which can be expressed as:
\begin{equation}
\begin{aligned}
  \ib{J}_l^B &= {{\bar B}^2}\bar{\ib{u}}/2 - {{\bar{\epsilon}}_{MHD}} \times \bar{\ib{B}} - \eta \nabla {{\bar{B}}^2}/2 \hfill \\
  \ib{J}_l^{B,Hall} &= \left( {\overline {\varepsilon \ib{j}}  \times \bar{\ib{B}}} \right) \times \bar{\ib{B}} - {{\bar{\epsilon}}_{Hall}} \times \bar{\ib{B}}, 
  \label{eqSpaceTrans}
\end{aligned}
\end{equation}
where $\bar{\epsilon}$ is defined in the same manner as before.

\begin{equation}
\begin{aligned}
  {{\bar{\epsilon}}_{MHD}} &= \overline {\ib{u} \times \ib{B}}  - \bar{\ib{u}} \times \bar{\ib{B}} \hfill \\
  {{\bar{\epsilon}}_{Hall}} &=  - \overline {\varepsilon \ib{j} \times \ib{B}}  + \overline {\varepsilon \ib{j}}  \times \bar{\ib{B}}.
\end{aligned}
\end{equation}

$\Pi_l^B$ and $\Pi_l^{B,\mathrm{Hall}}$ are, respectively, the MHD magnetic energy cascade term and the Hall magnetic energy cascade term.
\begin{equation}
\begin{aligned}
  \Pi _l^B &=  - {{\bar{\epsilon}}_{MHD}} \cdot \left( {\nabla  \times \bar{\ib{B}}} \right) \hfill \\
  \Pi _l^{B,Hall} &=  - {{\bar{\epsilon}}_{Hall}} \cdot \left( {\nabla  \times \bar{\ib{B}}} \right). 
  \label{eq25}
\end{aligned}
\end{equation}

$T_{1,l}$ and $T_{2,l}$ are the magnetic field-line compression term and the magnetic field-line stretching term, respectively, which can be expressed as:
\begin{equation}
\begin{aligned}
  {T_{1,l}} &= -{{\bar{B}}^2}\left( {\nabla  \cdot \bar{\ib{u}}} \right)/2 \hfill \\
  {T_{2,l}} &= \bar{\ib{B}}\bar{\ib{B}}:\nabla \bar{\ib{u}},
\label{eq26}
\end{aligned}
\end{equation}
the magnetic field-line compression term exists only in compressible turbulence. $D_l^B$ is the Ohmic dissipation term.

\begin{figure}
\centering
\includegraphics[width=0.5\textwidth]{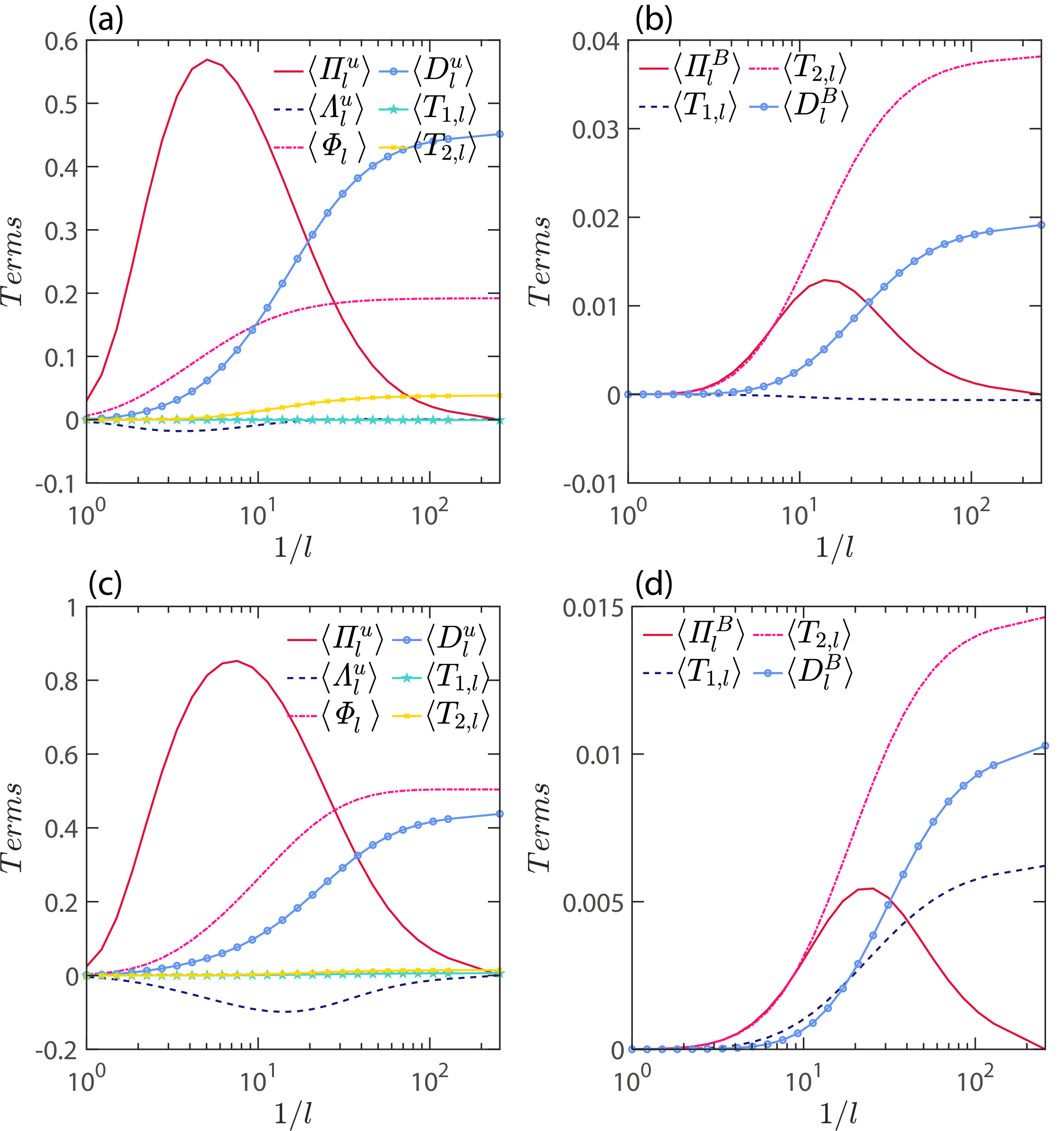}
\caption{For M0.2H0.1 at $t=5$: (a) coarse-graining results for kinetic energy and (b) magnetic energy. (c) and (d) show the corresponding results for M2H0.05.
\label{fig2}}
\end{figure}

At $t=5$, the coarse-graining results for M0.2H0.1 and M2H0.05 are shown in Fig. \ref{fig2}.
From Fig. \ref{fig2}(a), it can be seen that the cascade terms $\Pi_l^u$ and $\Lambda_l^u$ vanish at both the largest and the smallest scales. The deformation work $\Pi_l^u$ is positive, while the baroclinic work $\Lambda_l^u$ is very small and close to zero, as dictated by the nearly incompressible nature of the flow. Likewise, $T_{1,l}$ is also close to zero. Since $t=5$ corresponds to the kinematic stage of the turbulent dynamo, the magnetic energy is still small at this point, and the field-line stretching term $T_{2,l}$ is accordingly relatively small, though still clearly far larger than $T_{1,l}$. Although $\Phi_l$ is also associated with compressible turbulence, it attains a considerable magnitude. This is because the Mach number is 0.2, not strictly incompressible. The sound speed is relatively high, leading to a correspondingly large pressure and hence an enhanced value of this term. Together with the viscous dissipation, this term transfers kinetic energy to internal energy. The viscous dissipation term dominates at the smallest scales, far exceeding all other terms, indicating that it would decay without the sustained injection of OU forcing to maintain the root-mean-square velocity. Fig. \ref{fig2}(b) shows the distribution of the magnetic energy terms. It can be seen that when considering only the magnetic energy evolution, $T_{2,l}$ is far larger than $T_{1,l}$, with the latter being close to zero. During the kinematic stage, $T_{2,l}$ also clearly exceeds the Ohmic dissipation term $D_l^B$, indicating that the turbulent dynamo is operating with high efficiency at this stage. As time evolves, the gap between magnetic-energy production and dissipation gradually narrows, and saturation is reached when the two become approximately balanced. The cascade term behaves similarly to its kinetic energy counterpart, but peaks at smaller scales, consistent with the energy spectrum results presented earlier. 

Fig. \ref{fig2}(c) and (d) show the corresponding results for the supersonic case. The cascade terms are similar to those in the subsonic case, although the magnitude of the baroclinic work $\Lambda_l^u$ is noticeably larger. The pressure-dilatation term $\Phi_l$ exceeds the viscous dissipation term and becomes the dominant mechanism of turbulent energy loss. Owing to the small magnetic energy, both magnetic-energy-related terms $T_{1,l}, T_{2,l}$ are close to zero and far smaller than the kinetic-energy-related terms. As for the magnetic energy terms, the rest of the picture remains largely unchanged: the magnetic field-line compression term $T_{1,l}$ gradually increases, yet still does not surpass $T_{2,l}$. Studies have shown that $T_{2,l}$ is the decisive factor for magnetic energy growth in the turbulent dynamo, its efficiency far exceeding that of $T_{1,l}$ \citep{federrathMachNumberDependence2011,yangEnergyCascadeIts2016}.

\subsection{Turbulent Topology Evolution}
Gradient-tensor geometrical invariants (GTGIs) are an important tool for studying turbulent topology and have been extensively investigated; for the fundamentals, the reader is referred to the relevant literature \citep{chongGeneralClassificationThreedimensional1990,gaoTopologicalDynamicCharacteristics2026}. The velocity gradient tensor is $A_{ij} = \partial_ju_i$. For incompressible turbulence, the three invariants $P_A$, $Q_A$, and $R_A$ can be expressed as:
\begin{equation}
\begin{aligned}
  {P_A} &= \nabla  \cdot \ib{u} = 0 \hfill \\
  {Q_A} &= -\dfrac{1}{2}{\rm tr}(\mathbf{A}^2)=\dfrac{1}{2}\left( {||\Omega |{|^2} - ||\mathbf{S}|{|^2}} \right) \hfill \\
  {R_A} &= -\dfrac{1}{3}{\rm tr}(\mathbf{A}^3) =  - \det (\mathbf{A}). 
\end{aligned}
\end{equation}

$Q_A$ and $R_A$ can each be decomposed as $Q_A = Q_S + Q_\omega$, $R_A = R_S + R_\omega$, where:
\begin{equation}
\begin{aligned}
  &{Q_S} =  - \frac{1}{2}||\mathbf{S}|{|^2},{Q_\omega } = \dfrac{1}{2}||\Omega |{|^2} \hfill \\
  &{R_S} =  - \dfrac{1}{3}{\text{tr}}({\mathbf{S}^3}),{R_\omega } =  - \dfrac{1}{4}\omega  \cdot \mathbf{S} \cdot \omega,
\end{aligned}
\end{equation}
here $\mathbf{S} = (\mathbf{A} + \mathbf{A}^T)/2$ and $\mathbf{\Omega} = (\mathbf{A} - \mathbf{A}^T)/2$ correspond to the pure strain-rate tensor and the pure rotation-rate tensor, respectively. The 2D joint probability density distribution function (PDF) plots of these invariants can yield rich topological insights into the turbulence.

Analogously, researchers have proposed the method of magnetic field gradient tensor invariant analysis. The magnetic field gradient tensor is $X_{ij} = \partial_jB_i$, with $\mathbf{K} = (\mathbf{X}+\mathbf{X}^T)/2$ and $\mathbf{J} = (\mathbf{X}-\mathbf{X}^T)/2$ (note that this $\mathbf{J}$ is the antisymmetric part of the magnetic-gradient tensor, distinct from the spatial transport term $\ib{J}_l$ in this work),
\begin{equation}
\begin{aligned}
  Q_X &= -\dfrac{1}{2}{\rm tr}(\mathbf{X}^2)= \frac{1}{2}\left( \|\mathbf{J}\|^2 - \|\mathbf{K}\|^2 \right) \\
  R_X &= -\dfrac{1}{3}{\rm tr}(\mathbf{X}^3)= -\det(\mathbf{X}).
\end{aligned}
\end{equation}

$Q_X$ and $R_X$ can each be decomposed as $Q_X = Q_K + Q_J$, $R_X = R_K + R_J$, where:
\begin{equation}
\begin{aligned}
  &{Q_K} =  - \dfrac{1}{2}||\mathbf{K}|{|^2},{Q_J } = \frac{1}{2}||\mathbf{J}|{|^2} \hfill \\
  &{R_K} =  - \dfrac{1}{3}{\text{tr}}({\mathbf{K}^3}),{R_J } =  - \frac{1}{4}\ib{j} \cdot \mathbf{K} \cdot \ib{j}. \hfill \\
\end{aligned}
\end{equation}

\begin{figure}
\centering
\includegraphics[width=0.5\textwidth]{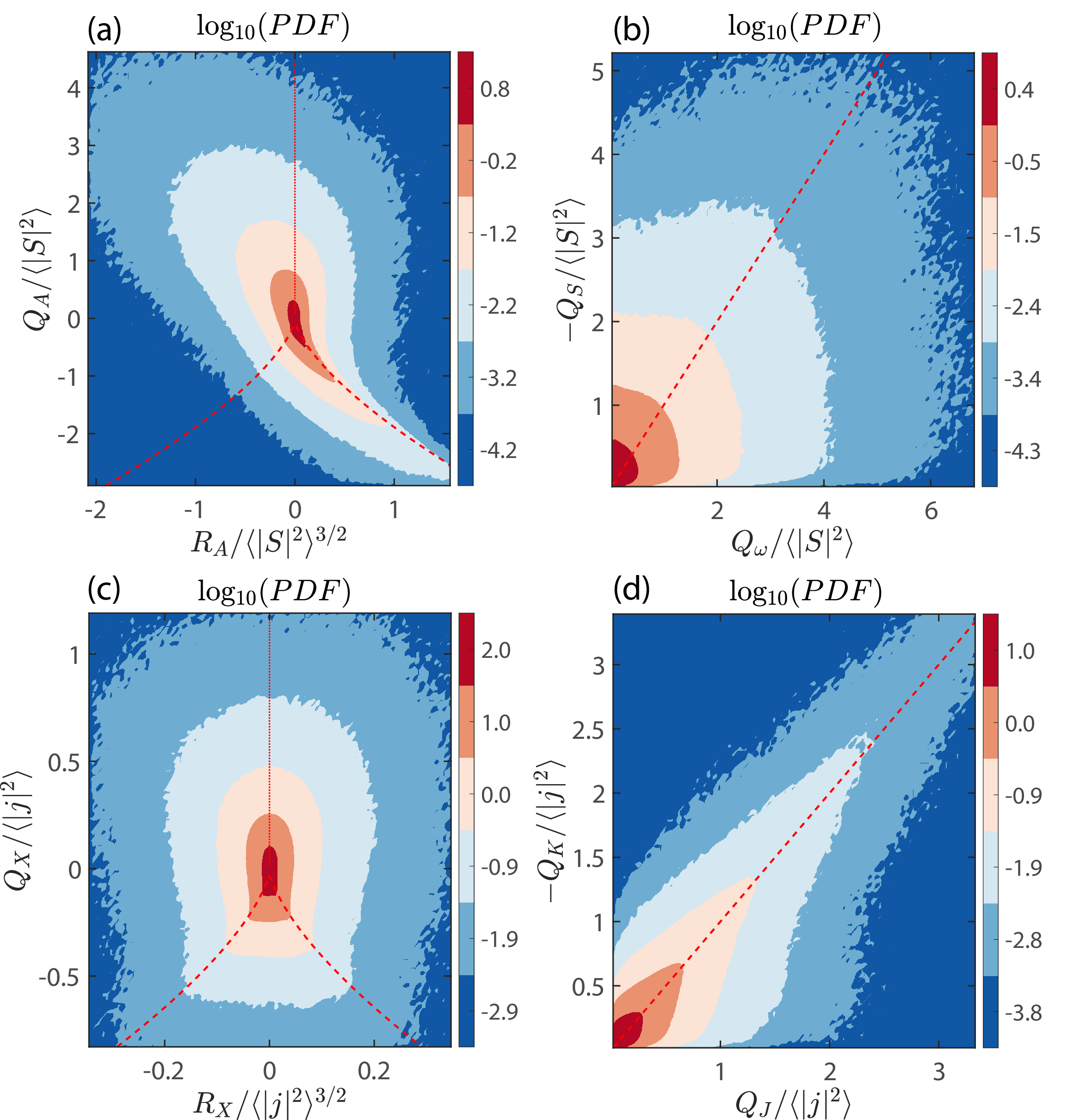}
\caption{For M0.2H0.1 at $t=15$: 2D joint PDF plots of the velocity gradient tensor invariants. (a) $Q_A$, $R_A$; (b) $-Q_S$, $Q_\omega$. (c)–(d) show the corresponding plots for the magnetic field gradient tensor.
\label{fig3}}
\end{figure}

Fig. \ref{fig3} presents the 2D joint PDF plots of the invariants of $\mathbf{A}$ and $\mathbf{X}$ for the M0.2H0.1 run at $t=15$. In Fig. \ref{fig3}(a), the $Q_A$–$R_A$ joint PDF exhibits the classic teardrop shape \citep{chongGeneralClassificationThreedimensional1990}: the upper-left "head" corresponds to the vortex-dominated region with $Q>0$ (vortex stretching), while an elongated "tail" extends toward the lower right along the $R>0$ side, corresponding to sheet-like structures with $Q<0$. This tendency follows from the restricted Euler equations \citep{cantwellExactSolutionRestricted1992, dasilvaInvariantsVelocitygradientRateofstrain2008}. Taking the gradient of the momentum equation and using the material derivative yields the evolution equation for $\mathbf{A}$,
\begin{equation}
\begin{aligned}
\frac{{\rm D} A_{ij}}{{\rm D}t} = -A_{ik}A_{kj} - \frac{1}{\rho}\frac{\partial^2 p}{\partial x_i\partial x_j} + \nu\nabla^2 A_{ij},
\label{eq34}
\end{aligned}
\end{equation}
the first term on the right is the self-interaction term, which by definition gives ${\rm D}Q_A/{\rm D} t = -3R_A,\ {\rm D}R_A/{\rm D} t = 2Q_A^2/3$ and drives the distribution toward the teardrop shape. The second term, i.e., the Hessian term, stabilizes this teardrop-shaped distribution, and the third is the viscous dissipation term. Panel (b) presents the joint PDF of $-Q_S$ and $Q_\omega$, which is roughly symmetric about the diagonal, suggesting that $\langle S_{ij}S_{ji}\rangle \approx \langle\omega^2\rangle/2$ holds in a statistical sense \citep{betchovInequalityConcerningProduction1956}. The distribution is rather diffuse and not tightly clustered near the diagonal, indicating that strain-dominated and rotation-dominated regions coexist in the turbulent flow.

The joint $Q_X$ and $R_X$ distribution in Fig. \ref{fig3}(c) is cigar-shaped and roughly symmetric about $R_X=0$, in striking contrast to the teardrop shape of the velocity field $Q_A$–$R_A$ distribution. This can be explained by a derivation analogous to the restricted Euler approach: taking the gradient of the magnetic field evolution equation yields an evolution equation for $\mathbf{X}$ without the self-interaction term $\mathbf{X}^2$, hence no specific topology emerges. In panel (d), $-Q_K$ and $Q_J$ cluster along the diagonal far more tightly than $-Q_S$ and $Q_\omega$. This indicates that the symmetric (stretching) and antisymmetric (current) parts of the magnetic-gradient tensor usually have similar magnitudes. The reason is straightforward: both parts are derived from the same field. The antisymmetric part $\mathbf{J}$ carries the current density $\nabla\times{\ib{B}}$, while the symmetric part $\mathbf{K}$ measures how the same field lines are stretched and sheared. In MHD turbulence, field-line stretching produces magnetic gradients and currents together, so $-Q_K$ and $Q_J$ rise and fall jointly. For the velocity gradient, the coupling between strain and vorticity is much weaker. Vorticity is $\nabla\times{\ib{u}}$, but the strain rate $\mathbf{S}$ is also directly affected by the pressure Hessian in the momentum equation, which drops out of the vorticity equation. As a result, a region can be dominated by strain with weak vorticity (pure shear) or dominated by vorticity with weak strain (solid-body rotation). These two components can therefore vary independently, giving the broader scatter seen in the $-Q_S$-$Q_\omega$ plane.

\begin{figure}
\centering
\includegraphics[width=0.5\textwidth]{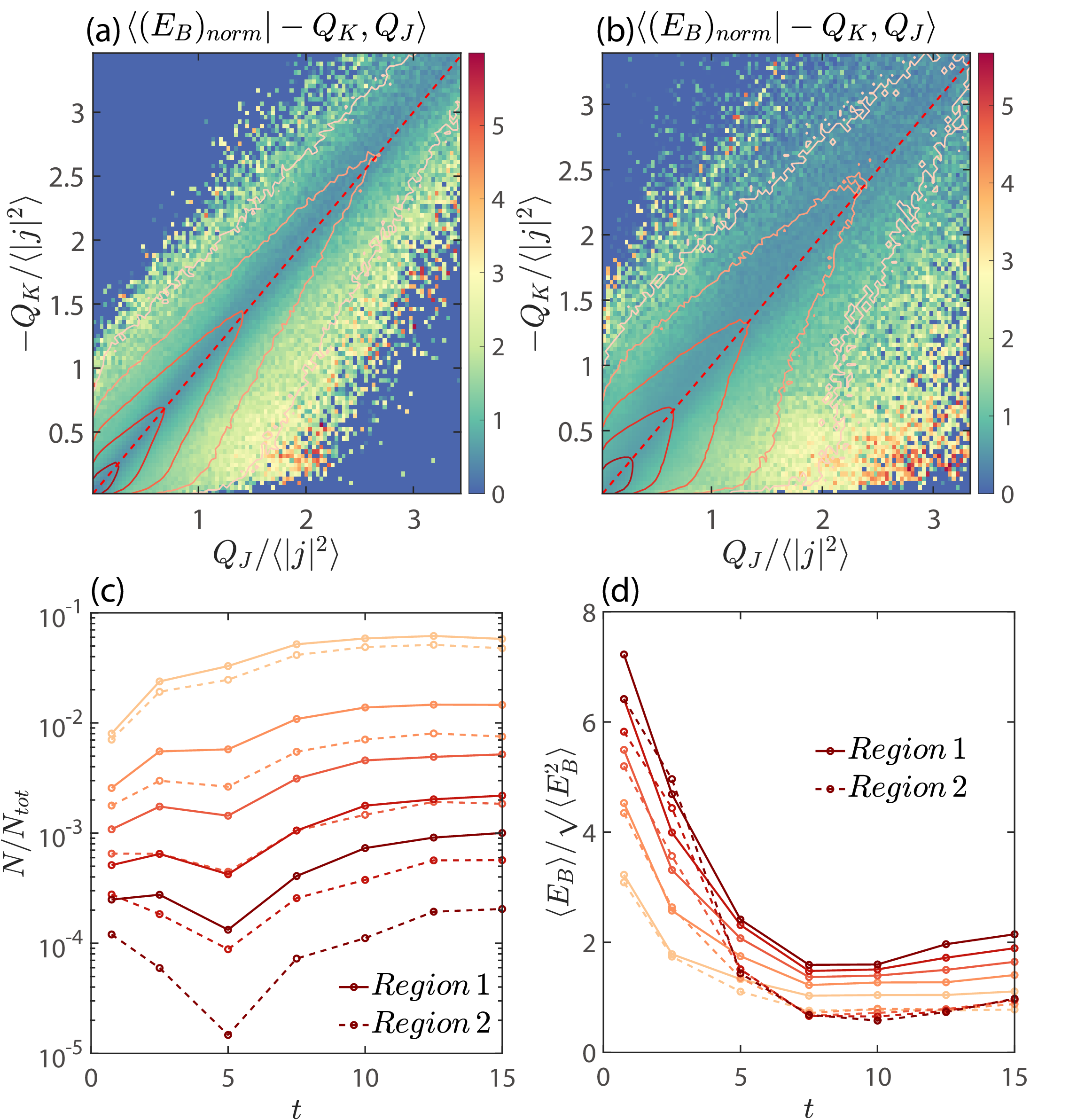}
\caption{For M0.2H0.1: (a) $t=5$ and (b) $t=15$ — changes in magnetic energy topology induced by the Hall effect. (c) Volume fractions of different regions, where Region 1 and Region 2 denote the regions below and above the diagonal, respectively. In Region 1, from light to dark, the zones lie below boundary lines parallel to the diagonal passing through $x = 0.6x_{\mathrm{rms}}$, $x = 1.2x_{\mathrm{rms}}$, $x = 1.8x_{\mathrm{rms}}$, $x = 2.4x_{\mathrm{rms}}$, and $x = 3x_{\mathrm{rms}}$, respectively. In Region 2, from light to dark, the zones lie above boundary lines parallel to the diagonal passing through $y = 0.6y_{\mathrm{rms}}$, $y = 1.2y_{\mathrm{rms}}$, $y = 1.8y_{\mathrm{rms}}$, $y = 2.4y_{\mathrm{rms}}$, and $y = 3y_{\mathrm{rms}}$, respectively. (d) shows the magnetic-energy-weighted averages in different regions.
\label{fig4}}
\end{figure}

Comparing M0.2H0.1 with M0.2H0, or comparing M0.2H0.1 with its own earlier stage (where the Hall effect is initially weak and gradually becomes pronounced later on), no change whatsoever is observed in the shape of the velocity-field $Q_A$–$R_A$ plots or $-Q_S$-$Q_\omega$ plots. This indicates that the Hall effect has virtually no influence on the topological structure of the velocity field. Since the Hall effect acts on the velocity field only indirectly, this outcome is physically plausible. The $Q_X$–$R_X$ distribution of the magnetic field gradient tensor reveals no discernible effect either; only $-Q_K$–$Q_J$ exhibits a distinct difference, as shown in Fig. \ref{fig4}.

Fig. \ref{fig4}(a) and (b) show that the Hall effect markedly alters the $-Q_K$-$Q_J$ distribution of the magnetic-gradient tensor. This selectivity is physically natural: the Hall term modifies the induction equation directly and only feeds back onto the velocity field through the Lorentz force. In pure MHD, the induction equation $\partial_t {\ib{B}} = \nabla\times({\ib{u}}\times{\ib{B}}) + \cdots$ implies that magnetic strain ${\mathbf{K}}$ and current-related rotation ${\mathbf{J}}$ are generated by the same velocity-driven stretching process, so $-Q_K$ and $Q_J$ stay close to each other. The Hall term replaces this single advection velocity with the electron velocity ${\ib{u}}_e = {\ib{u}} - \varepsilon{\ib{j}}$, introducing an additional nonlinearity that can amplify current structures without a corresponding increase in the local magnetic strain. Consequently, a given $-Q_K$ can support a larger $Q_J$, and the distribution develops a tail toward the $Q_J$ axis. As the Hall effect strengthens in time, magnetic energy increasingly clusters in current-dominated configurations, where strong currents coexist with relatively modest magnetic strain.

To further quantify this trend, the domain is divided into Region 1 and Region 2, where Region 1 is the lower half of the diagonal and Region 2 is the upper half. In Region 1, a family of lines parallel to the diagonal is drawn passing through the points $x = 0.6x_{\mathrm{rms}}$, $x = 1.2x_{\mathrm{rms}}$, $x = 1.8x_{\mathrm{rms}}$, $x = 2.4x_{\mathrm{rms}}$, and $x = 3x_{\mathrm{rms}}$, with $x = Q_J / \langle|{j}|^2\rangle$. The statistics for the region below each of these lines are shown in (c) and (d) as solid curves, with darker colors indicating greater distance from the diagonal. Likewise, for Region 2, a family of lines parallel to the diagonal is drawn passing through $y = 0.6y_{\mathrm{rms}}$, $y = 1.2y_{\mathrm{rms}}$, $y = 1.8y_{\mathrm{rms}}$, $y = 2.4y_{\mathrm{rms}}$, and $y = 3y_{\mathrm{rms}}$, with $y = -Q_K / \langle|{j}|^2\rangle$. The statistics for the region above each of these lines are shown as dashed curves in (c) and (d), again with darker colors indicating greater distance from the diagonal. From (c), it can be seen that after an initial phase of turbulent development, the diagonal dispersion persists, with the volume fractions of regions farther from the diagonal generally increasing before leveling off at late times. This indicates that the Hall effect tends to shift the magnetic energy topology toward the $Q_J$ axis, implying that the phase-space structure of the saturated magnetic energy is dominated by the current tensor $\mathbf{J}$ rather than by magnetic stretching ${\mathbf{K}}$ — strong-current regions become the primary spatial carriers of magnetic energy, a topological tendency absent in the pure MHD dynamo.

Fig. \ref{fig4}(d) presents the mean normalized magnetic energy in each region. In Region 1, the mean normalized magnetic energy initially decreases, then increases with time, with larger values found farther from the diagonal. The subregion farthest from the diagonal eventually reaches a normalized magnetic energy of approximately 2.1. In Region 2, the late-time values remain close to unity and show no systematic increase with distance from the diagonal. Together with the volume fractions shown in panel (c), these results indicate that magnetic energy becomes increasingly concentrated in current-dominated regions near the $Q_J$ axis.

The same trend is seen when M0.2H0 and M0.2H0.1 are compared at the same time, confirming that this broadening of the $-Q_K-Q_J$ distribution is genuinely attributable to the Hall effect. 

\begin{figure}
\centering
\includegraphics[width=0.5\textwidth]{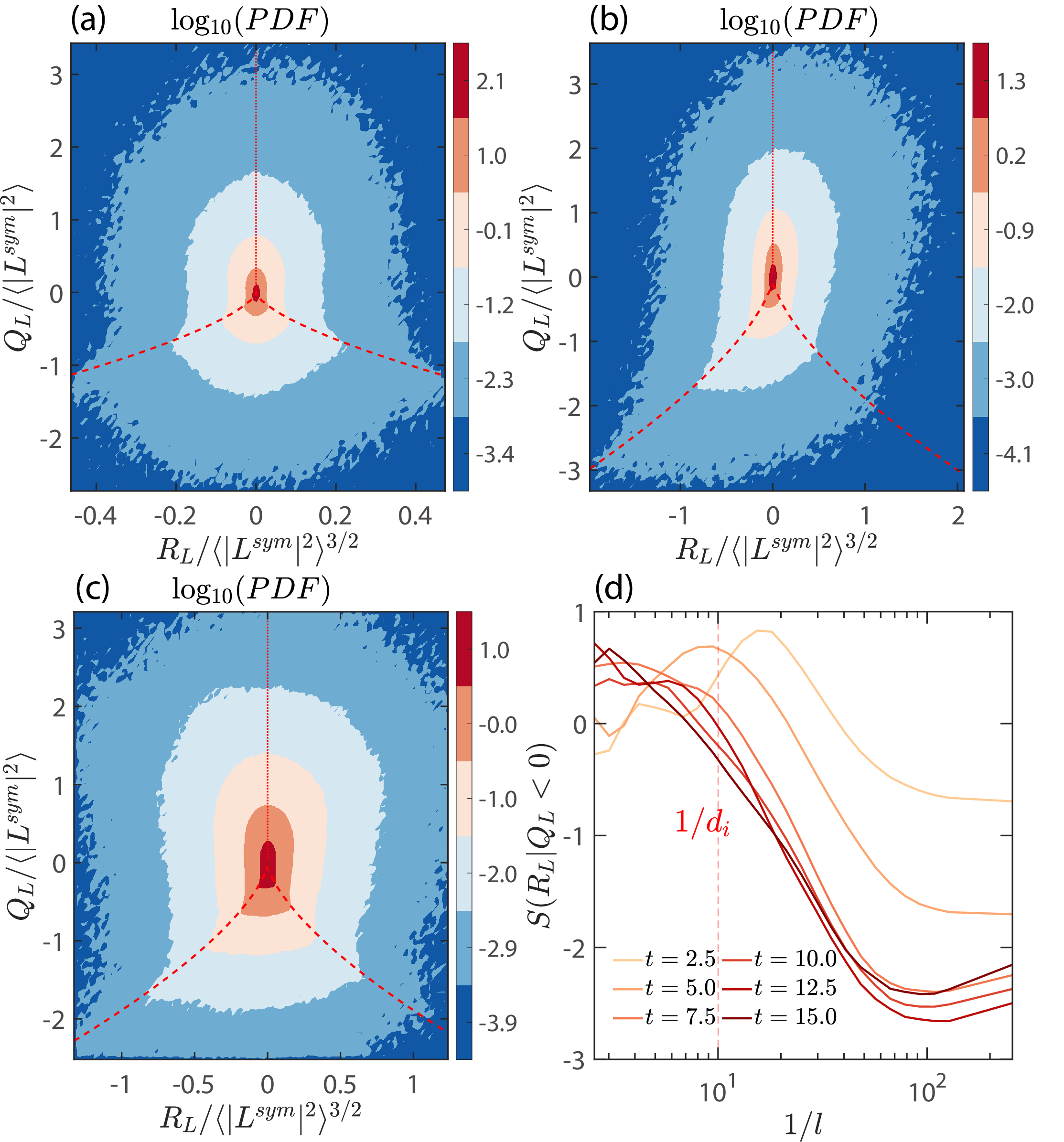}
\caption{(a) $Q_L$–$R_L$ distribution for case M0.2H0 at $t=15$ and $1/l=256$. (b) $Q_L$–$R_L$ distribution for case M0.2H0.1 at $t=15$ and $1/l=256$. (c) Same as (b), but for $1/l=12.8$. (d) Skewness of $R_L$ conditioned on $Q_L<0$ at different scales for case M0.2H0.1.
\label{Fig5}}
\end{figure}

The Hall effect appears only to make the $-Q_K$–$Q_J$ distribution more diffuse and has little impact on the $Q_X$–$R_X$ topology. However, when we consider $\mathbf{L}=\nabla(\nabla\times\ib{B})$ instead, more structural changes emerge in Fig. \ref{Fig5}. 

Similarly, we decompose $\mathbf{L}$ into its symmetric part $\mathbf{L}^{\mathrm{sym}}$ and antisymmetric part $\mathbf{L}^{\mathrm{asym}}$, and normalize by the former. Fig. \ref{Fig5}(a) and (b) show the $Q_L$–$R_L$ distribution of the current-density gradient tensor $\mathbf{L}=\nabla(\nabla\times{\ib{B}})$ for pure MHD (M0.2H0) and Hall MHD (M0.2H0.1), respectively. In the pure MHD case, no clear preference for sheet-like or tube-like structures is observed. In contrast, the Hall MHD case shows a marked tendency toward tube-like structures, yielding a slightly broader teardrop-shaped distribution; this behavior can also be understood from the restricted Euler equations. Taking the curl and then the gradient of the magnetic field evolution equation including the Hall term gives the evolution equation for $\mathbf{L}$, which contains a self-interaction term, 
\begin{equation}
\begin{aligned}
    \frac{{\rm D} L_{ij}}{{\rm D}t} = \varepsilon L_{ik}L_{kj} + \eta\nabla^2 L_{ij} + \cdots,
\end{aligned}
\end{equation}
compared with the velocity gradient tensor, the self-interaction term for the current-density gradient tensor carries a coefficient $0<\varepsilon<1$, has no minus sign, and is accompanied by more numerous additional terms. Consequently, the distribution takes the form of a broader teardrop oriented in the opposite direction.

However, Fig. \ref{Fig5}(c) shows that at larger scales this shift toward tube-like structures rapidly disappears. To systematically investigate the scale dependence and temporal evolution of this trend, we define the conditional skewness,
\begin{equation}
\begin{aligned}
S(R_L\,|\,Q_L<0)=\dfrac{\langle \tilde{R}_L^{\,3}\rangle}{\langle \tilde{R}_L^{\,2}\rangle^{3/2}},\qquad \tilde{R}_L = (R_L|Q_L<0)-\langle (R_L|Q_L<0)\rangle,
\end{aligned}
\end{equation}
where $\langle (R_L|Q_L<0)\rangle$ denotes the average over the subensemble satisfying $Q_L<0$. Panel (d) shows that at small scales the skewness is negative, with its minimum stabilizing between $-2$ and $-3$ during the evolution. This indicates that current structures at sub-ion scales are dominated by tube-like filaments. Near the Hall scale, this trend is rapidly suppressed and the skewness approaches zero, reflecting a balance between tube-like and sheet-like structures. At larger scales, the Hall term becomes ineffective and the dynamics return to a more MHD-like regime, so large-scale current sheet structures are retained. These results can be understood in light of previous findings: the Hall term modifies the induction equation by advecting the magnetic field with the electron velocity ${\ib{u}}_e={\ib{u}}-\varepsilon{\ib{j}}$ and by exciting whistler waves at sub-ion scales. Whistler waves propagate along field lines with helical magnetic-field orbits, fragmenting small-scale current sheets into tubular current filaments while leaving larger-scale sheets essentially intact \citep{miuraFormationFineStructures2024,deguchiSheardrivenHallmagnetohydrodynamicDynamos2022}.

In summary, the $Q$–$R$ distributions of the velocity and magnetic fields are consistent with previous classical results. The $Q_A$–$R_A$ topological characteristics of the velocity field and the $Q_X$–$R_X$ topological characteristics of the magnetic field are virtually unaffected by the Hall effect. The Hall effect does, however, significantly alter the joint distribution of $-Q_K$ and $Q_J$. The Hall effect introduces an additional nonlinearity that can amplify current structures without a corresponding increase in the local magnetic strain, thereby making the distribution more diffuse near the diagonal and concentrating more magnetic energy near the $Q_J$ region. Furthermore, the Hall effect disrupts current sheets at small scales, generating tubular structures while leaving large-scale current sheets intact, consistent with earlier findings.

\subsection{The Hall Cascade Term}
According to the derivation, the influence of the Hall effect on MHD is concentrated in the spatial transport term and the cascade term. We now examine the properties of these two terms in turn, beginning with the cascade term. 

\begin{figure}
\centering
\includegraphics[width=0.5\textwidth]{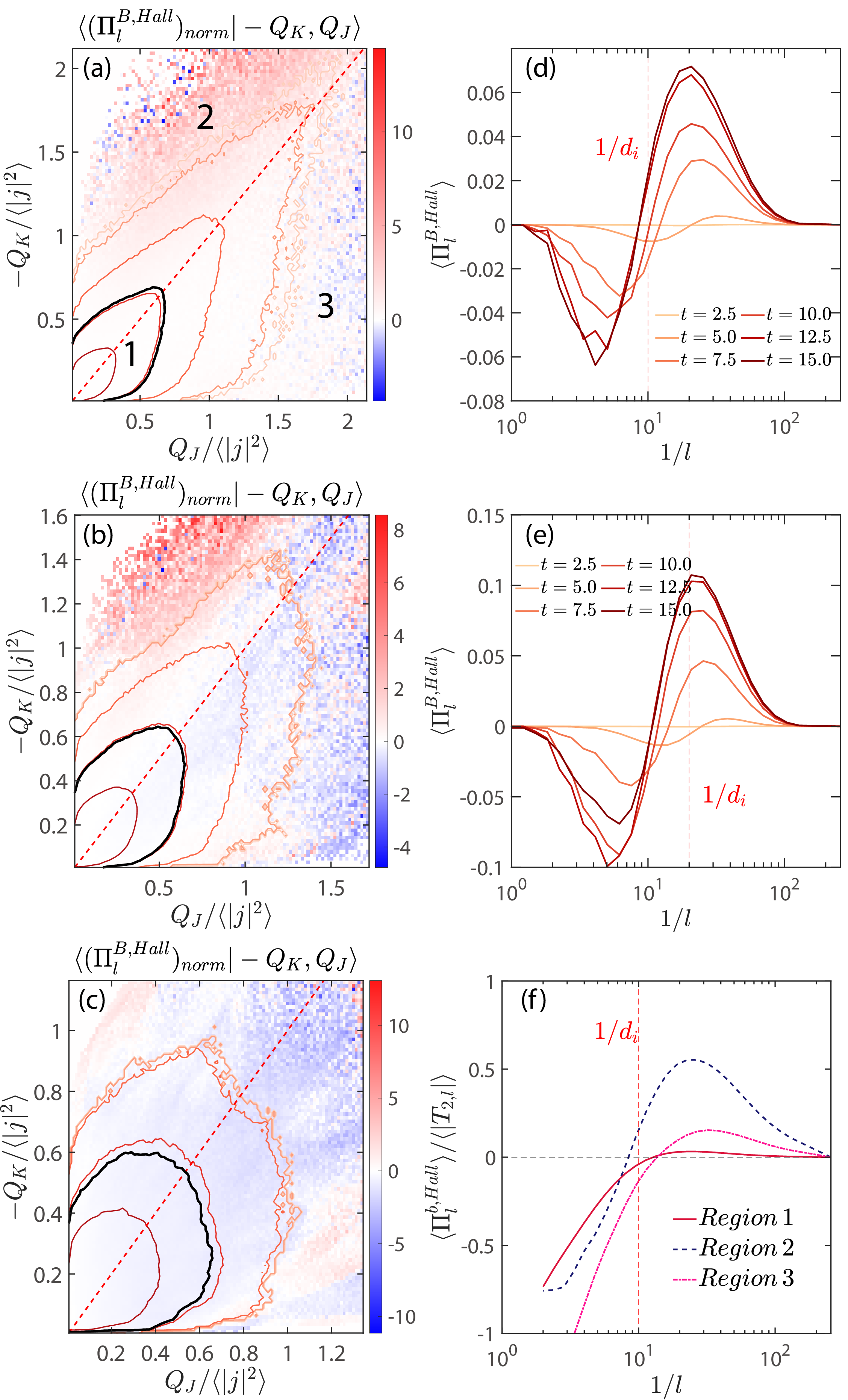}
\caption{Conditional mean distribution of the Hall cascade against the $-Q_K$–$Q_J$ background for M0.2H0.1 at $t=10$, overlaid with contour lines. (a), (b), and (c) correspond to $1/l=25.6$, $1/l=10$, and $1/l=4$, respectively, where $1/l=10$ corresponds to the Hall scale $1/d_i$. Three newly defined regions are marked in (a): Region 1, the trivial zone containing 90\% of the volume; Region 2, the zone above the diagonal excluding Region 1; and Region 3, the zone below the diagonal excluding Region 1. (d) and (e) show the scale-by-scale Hall cascade for M0.2H0.1 and M0.2H0.05, respectively. (f) Scale-by-scale statistics of the conditional averages over the three regions.
\label{Fig6}}
\end{figure}

Fig. \ref{Fig6} shows the conditional mean distribution of the Hall cascade term in the $-Q_K$-$Q_J$ plane for run M0.2H0.1 at $t=10$, with contour lines representing the underlying joint PDF. Panels (a)-(c) correspond to $1/l=25.6$, $10$, and $4$, respectively. It is clearly seen that at the small scale $1/l=25.6$, the Hall cascade is predominantly positive. At $1/l=10$, which corresponds to the Hall scale $1/d_i$ (since $\varepsilon=d_i/L_0=0.1$ and $L_0=1$), the region near the $Q_J$ axis has already transitioned to an inverse cascade, while the region near the $-Q_K$ axis remains in a forward cascade. At the large scale $1/l=4$, the cascade is predominantly inverse. This indicates that the Hall effect tends to drive a forward cascade at small scales and an inverse cascade at large scales, with the reversal occurring near the Hall scale, consistent with previous findings from the shell-to-shell method \citep{mininniEnergyTransferHallMHD2007,halderContributionHallTerm2023}.

Fig. \ref{Fig6}(d) and (e) show the scale-by-scale Hall cascade for M0.2H0.1 and M0.2H0.05, respectively, at multiple times, with darker colors indicating later times. The Hall scales for the two runs are $1/l=10$ and $1/l=20$, respectively, marked by red lines in the figure. A clear sign reversal of the Hall cascade is seen in the vicinity of this scale, inverse cascade at large scales and forward cascade at small scales. As time evolves, the magnitude of the cascade term steadily increases and reaches saturation near $t=12.5$. Notably, the crossover wavenumber between forward and inverse cascade shifts toward smaller wavenumbers over time and ultimately saturates near the Hall scale. This corresponds to the magnetic field transitioning from the kinematic stage to the nonlinear saturation stage: as the magnetic field develops and the Hall-induced transfer approaches saturation, the reversal scale of the Hall cascade settles near the natural benchmark set by the ion inertial scale $d_i$.

As shown in Fig. \ref{Fig6}(a), the trivial zone encompassing 90\% of the volume is defined as Region 1, marked by a thick solid black outline; of the remaining region, the portion above the diagonal is Region 2, and the portion below the diagonal is Region 3. The conditional averages of the Hall cascade are computed separately for each region. The results show that initially, both Region 2 and Region 3 exhibit a forward cascade overall, while the trivial zone remains near zero. Near the Hall scale, Region 3 (the $Q_J$-side) is the first to reverse into an inverse cascade, and shortly thereafter this inverse-cascade signal propagates to Region 2 (the $-Q_K$-side); at still larger scales, the trivial zone also exhibits an inverse cascade overall. The reversal is a property of the Hall term itself. The Hall term is proportional to both $\ib{j}$ and $\ib{B}$, so it is strongest in current-dominated regions, where magnetic energy preferentially clusters (Fig. \ref{fig4}). The observed ordering is consistent with this strength distribution.

As for its influence on the turbulent dynamo, the Hall cascade term exhibits no distinct spatial correlation with the field-line stretching term, so it does not directly modify the magnetic energy production; instead, its influence arises from the redistribution of magnetic energy across scales. As shown in Fig. \ref{Fig6}, the Hall cascade is inverse at large scales and forward at small scales, removing magnetic energy from the vicinity of the Hall scale and accumulating it at both larger and smaller scales. The additional energy transported to small scales is quickly dissipated, since the total magnetic dissipation dominates there. The magnetic energy accumulated at large scales, by contrast, is subject to little dissipation and therefore strengthens the field-line stretching production. Hence, the Hall cascade term, on the whole, slightly enhances the efficiency of the turbulent dynamo.

\subsection{Spatial Transport Term}
The spatial transport term is often overlooked in studies employing the coarse-graining method. In the shell-to-shell method, since only integrated results are considered, the spatial transport term, whose divergence integrates to zero, is also neglected. The MHD spatial transport term and the Hall spatial transport term have been given in Eq. (\ref{eqSpaceTrans}). Treating the Hall correction to the field-line stretching term separately, the Hall spatial transport $\ib{J}_l^{B, \mathrm{Hall}}$ can be decomposed into three physically meaningful flux components. Since only the divergences of these fluxes enter the energy budget (Eq. (\ref{eq24})), we give them below (neglecting magnetic resistivity):
\begin{equation}
\begin{aligned}
  \ib{J}_l^{B, \mathrm{Hall}} &= {\ib{J}_1} + {\ib{J}_2} + {\ib{J}_3} \hfill \\
  \nabla\cdot{\ib{J}_1} &=  \nabla\cdot(- {{\bar{B}}^2}\overline {\varepsilon \ib{j}} /2) \hfill \\
  \nabla\cdot{\ib{J}_2} &= \bar{\ib{B}}\bar{\ib{B}}:\nabla\overline{\varepsilon \ib{j}} = \nabla\cdot\left[- {{\bar{B}}^2}\overline {\varepsilon \ib{j}} /2 + \left( {\overline {\varepsilon \ib{j}} \bar{ \ib{B}}} \right) \cdot \bar{\ib{B}} \hfill\right] \\
  \nabla\cdot{\ib{J}_3} &=  \nabla\cdot(- {{\bar{\epsilon}}}_{Hall} \times \bar{\ib{B}}), 
\end{aligned}
\label{eq33}
\end{equation}
$\ib{J}_1$ represents the Hall correction to the advection of magnetic energy by the velocity field, $\ib{J}_2$ represents the spatial transport resulting from the Hall correction to the field-line stretching term, and $\ib{J}_3$ represents the spatial transport induced by the Hall cascade term.

\begin{figure}
\centering
\includegraphics[width=0.5\textwidth]{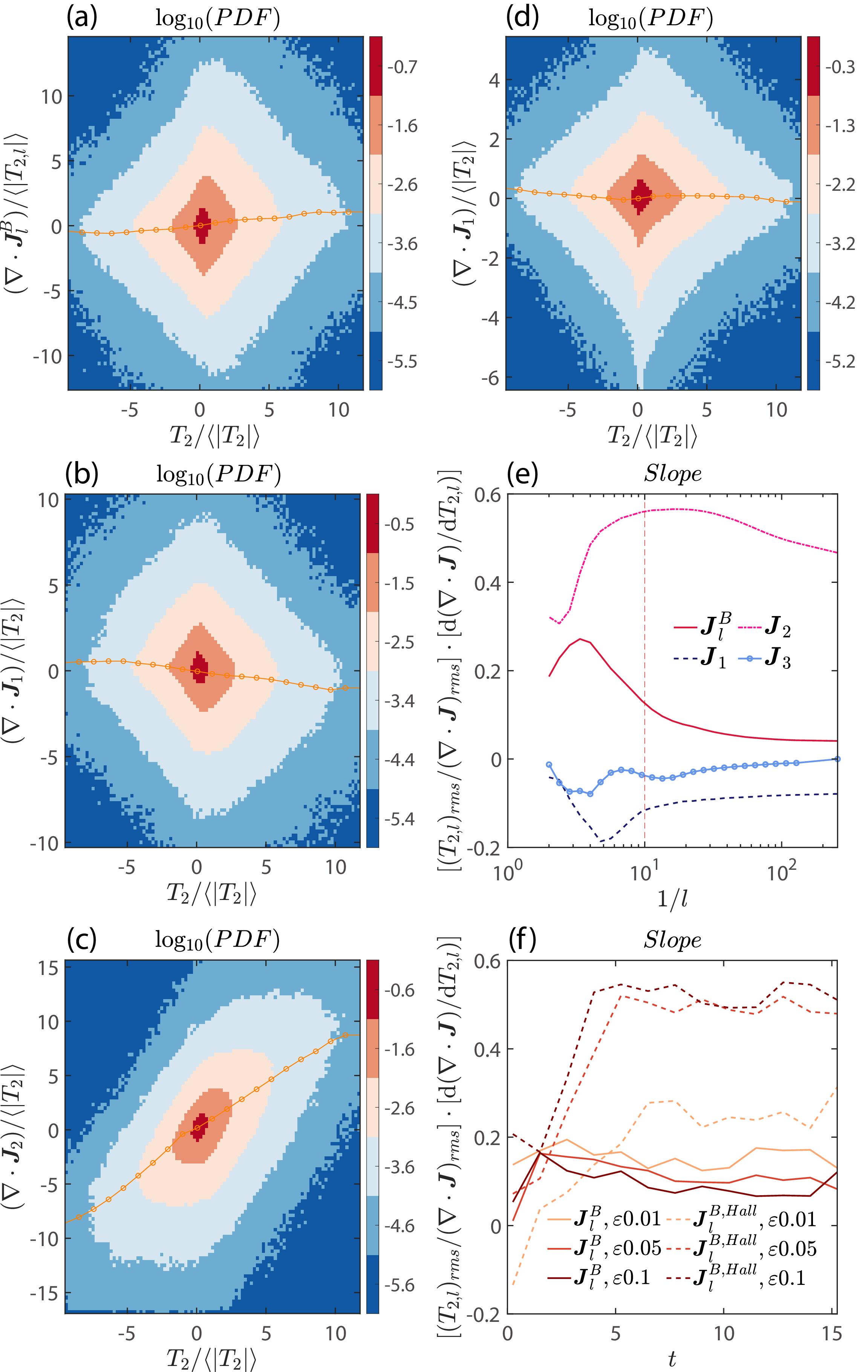}
\caption{2D PDF of the spatial transport terms versus the field-line stretching term for M0.2H0.1 at $t=10$, $1/l=25.6$. (a) MHD spatial transport term; (b) $\nabla\cdot\ib{J}_1$; (c) $\nabla\cdot\ib{J}_2$; (d) $\nabla\cdot\ib{J}_3$. (e) Conditional mean slope at different scales for M0.2H0.1 at $t=10$. (f) Time evolution of the slope at $1/l=25.6$ for different Hall parameters. The orange lines in panels (a)–(d) represent the conditional mean values.
\label{Fig7}}
\end{figure}

Fig. \ref{Fig7}(a)–(d) show the spatial distribution of each spatial transport term in relation to the field-line stretching term $T_{2,l}$ for M0.2H0.1 at $1/l=25.6$, $t=10$. The MHD spatial transport term exhibits a weak positive correlation with the field-line stretching term. $\nabla\cdot\ib{J}_1$ and $\nabla\cdot\ib{J}_3$ display a weak negative correlation, while $\nabla\cdot\ib{J}_2$ shows a strong positive correlation. This indicates that in regions where the field-line stretching term is large, $\nabla\cdot\ib{J}_2$ takes on large positive values. Referring to the magnetic energy equation, we find that this leads to a decrease in magnetic energy in those regions. Such a mechanism significantly weakens the field-line stretching term.

We then repeated this analysis at all filter scales. The quantity reported below is the slope of the conditional mean, normalized by the rms values so as to indicate its relative magnitude,
\begin{equation}
{k_{slope}} = \dfrac{{{\text{d}}\left\langle {\nabla  \cdot \ib{J}} \,|\, {T_{2,l}}\right\rangle }}{{{\text{d}}{T_{2,l}}}} \cdot \dfrac{{{{\left( {{T_{2,l}}} \right)}_{rms}}}}{{{{\left( {\nabla  \cdot \ib{J}} \right)}_{rms}}}}
\end{equation}

A positive slope indicates that magnetic energy is transported away from regions of strong field-line stretching, suppressing the turbulent dynamo, whereas a negative slope indicates enhancement. From Fig. \ref{Fig7}(e), it can be seen that the trends observed in panel (a)–(d) hold across all scales. The positive correlation between $\nabla\cdot\ib{J}_2$ and the field-line stretching term $T_{2,l}$ is far stronger than that of the other terms. Fig. \ref{Fig7}(f) shows the time evolution of the conditional mean slope between the spatial transport terms and the field-line stretching term at $1/l=25.6$ for different values of Hall parameter. After the turbulence has developed for some time, the slope of the Hall spatial-transport term stabilizes at a value clearly larger than that of the MHD transport term. With increasing $\varepsilon$, the slope of the Hall spatial-transport term grows while the MHD slope diminishes, indicating a progressively stronger suppression of the dynamo by the Hall effect. Notably, these slopes reach their steady values long before dynamo saturation and approximately steady throughout the subsequent growth of the magnetic field. The slope gap across different $\varepsilon$ is already fully established during the kinematic stage, after which each curve merely maintains its constant level. This may be the primary mechanism by which the Hall effect suppresses the turbulent dynamo.

\begin{figure}
\centering
\includegraphics[width=0.5\textwidth]{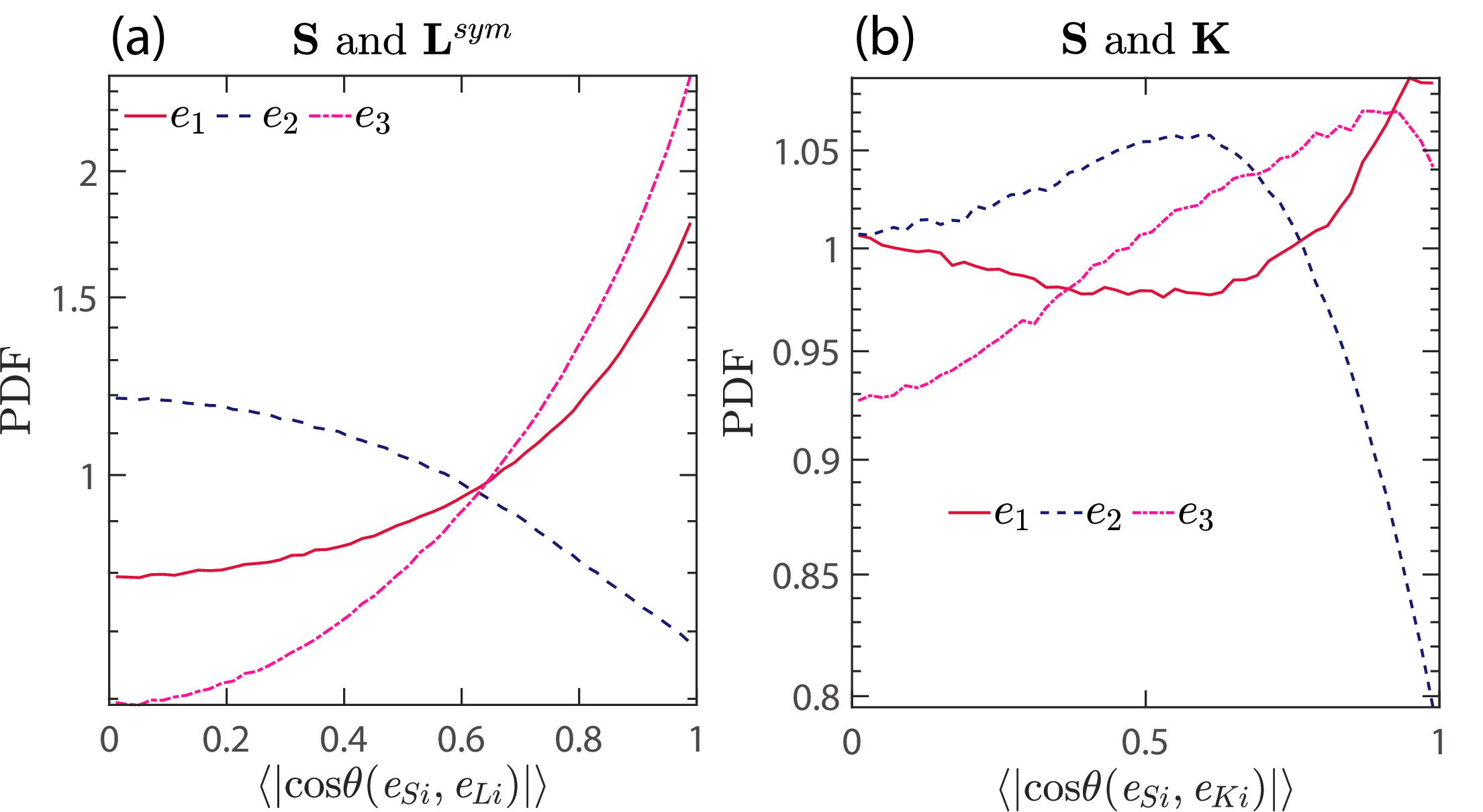}
\caption{Eigenvector alignments among the three tensors $\mathbf{S}$, $\mathbf{K}$, and $\mathbf{L}^{\mathrm{sym}}$ for case M0.2H0.1 at $t=10$ and $1/l=25.6$: (a) $\mathbf{S}$ vs. $\mathbf{L}^{\mathrm{sym}}$, (b) $\mathbf{S}$ vs. $\mathbf{K}$.
\label{Fig8}}
\end{figure}

The $\nabla\cdot\ib{J}_2$ term in the Hall spatial transport can be written in a form analogous to the magnetic field line stretching term as shown in Eq. (\ref{eq33}). Neglecting magnetic resistivity, the evolution equation for the magnetic field becomes
\begin{equation}
\begin{aligned}
    \left.\ib{B}\cdot\dfrac{{\rm D}\ib{B}}{{\rm D} t}\right|_{ue} = \ib{B}\ib{B}:\mathbf{S} - \varepsilon\ib{B}\ib{B}:\mathbf{L}^{\mathrm{sym}},
\end{aligned}
\end{equation}
where the antisymmetric part cancels out to zero, and ${\rm D/D}t|_{ue}=\partial_t+\ib{u}_{\rm eff}\cdot\nabla$ denotes the material derivative along $\ib{u}_{\rm eff}$. Let the eigenvalues of $\mathbf{S}$ in descending order be $\lambda_{S1},\lambda_{S2},\lambda_{S3}$ with corresponding eigenvectors $\ib{e}_{S1},\ib{e}_{S2},\ib{e}_{S3}$, and those of $\mathbf{L}^{\mathrm{sym}}$ be $\lambda_{L1},\lambda_{L2},\lambda_{L3}$ with eigenvectors $\ib{e}_{L1},\ib{e}_{L2},\ib{e}_{L3}$. Decomposing $\ib{B}$ along these directions yields
\begin{equation}
\begin{aligned}
    \ib{B}\cdot\dfrac{{\rm D}\ib{B}}{{\rm D} t} = \lambda_{S1}b_{S1}^2 + \lambda_{S2}b_{S2}^2 + \lambda_{S3}b_{S3}^2 - \varepsilon(\lambda_{L1}b_{L1}^2 + \lambda_{L2}b_{L2}^2 + \lambda_{L3}b_{L3}^2).
\end{aligned}
\end{equation}

It can be seen that when the magnetic field line stretching term $T_{2,l}$ is strong, the magnetic field tends to align with $\ib{e}_{S1}$, while $\nabla\cdot\ib{J}_2$ is simultaneously enhanced; recalling that $\nabla\cdot\ib{J}_2$ is the term $\varepsilon\sum_i\lambda_{Li}b_{Li}^2$, this implies that the magnetic field also tends to align with $\ib{e}_{L1}$. The alignment between eigenvectors can be quantified by the cosine function:
\begin{equation}
\begin{aligned}
    {\rm cos}\theta(\ib{e}_i, \ib{e}_j)=\ib{e}_i\cdot\ib{e}_j.
\end{aligned}
\end{equation}

Fig. \ref{Fig8} shows the eigenvector alignments among the three tensors $\mathbf{S}$, $\mathbf{K}$, and $\mathbf{L}^{sym}$. In panel (a), the PDF of $|{\rm cos}\theta|$ between the first and third eigenvectors of $\mathbf{S}$ and $\mathbf{L}^{sym}$ rises monotonically toward $|{\rm cos}\theta|=1$, indicating that their principal axes of stretching and compression tend to align. This alignment is absent in the pure MHD run (not shown), suggesting that it is induced by the Hall effect. As a comparison, panel (b) shows that the PDF of $|{\rm cos}\theta|$ for all three eigenvector pairs of $\mathbf{S}$ and $\mathbf{K}$ are similar to one another: despite seemingly sharp fluctuations, they cluster within a very narrow range, revealing no significant alignment between the two tensors.

Furthermore, we examined the correlation between $T_{2,l}$ and
$\nabla\cdot\ib{J}_2$ for case M0.2H0. Since the Hall coefficient vanishes in this run, the diagnostic above would be identically zero; for this correlation analysis we therefore artificially set the coefficient to unity, following an approach similar to Fig. \ref{Fig7}(c). The resulting slope is nearly zero, indicating that pure MHD does not induce alignment between $\mathbf{S}$ and $\mathbf{L}^{\mathrm{sym}}$ (not shown)

In fact, the step from the positive correlation between the field-line stretching term and its Hall-corrected spatial transport term, to the suppression of turbulent dynamo efficiency by the Hall spatial transport term, can also be expressed in equation form. We place this derivation in Appendix C and omit it here.

\section{Supersonic Simulation Results}
The foregoing results are all based on weakly compressible turbulence at $\mathcal{M}=0.2$, where compressibility effects are approximately negligible and magnetic field amplification is dominated by field-line stretching. However, many astrophysical environments are in a state of supersonic turbulence, whose small-scale dynamo properties differ significantly from the incompressible case: the growth rate is lower, the saturated magnetic-to-kinetic energy ratio is smaller, and the competition between compression and stretching becomes the central issue \citep{federrathMagneticFieldAmplification2016,nagdeoFluctuationDynamosSupersonic2026,casnerTurbulentHydrodynamicsExperiments2018}. This section briefly discusses the influence of the Hall effect on the supersonic turbulent dynamo.

\subsection{Topological Structures}
\begin{figure}
\centering
\includegraphics[width=0.5\textwidth]{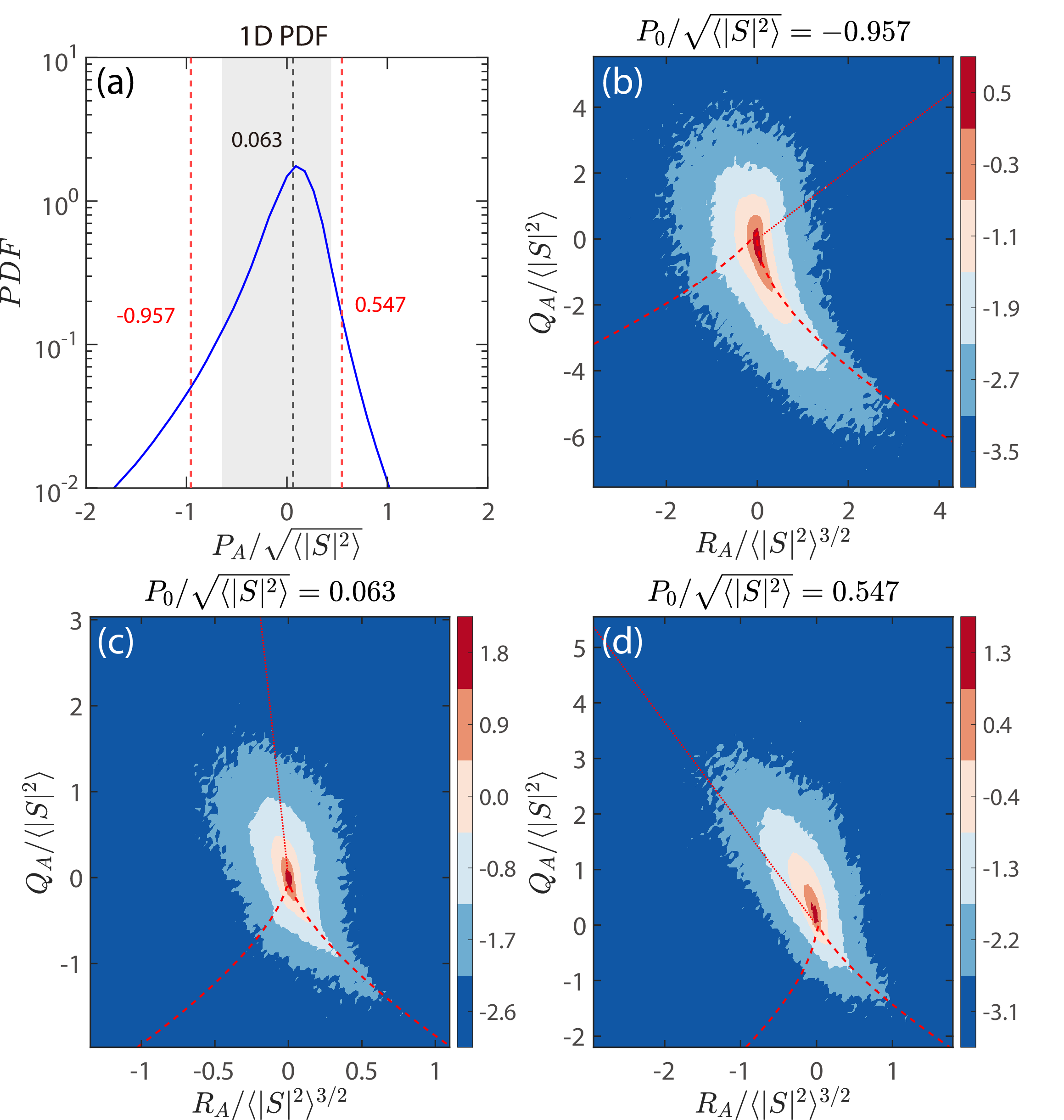}
\caption{$Q_A$–$R_A$ diagram for M2H0.05 at $t=15$. (a) Classification of $P_A$ and its distribution. (b), (c), and (d) show the joint PDF of $Q_A$ and $R_A$ for $P_A<0$, $P_A\sim0$, and $P_A>0$, respectively.
\label{Fig9}}
\end{figure}

In the supersonic case, $Q_A$ in the GTGIs framework is replaced by its compressible form,
\begin{equation}
{Q_A} = \dfrac{1}{2}\left( {{P_A^2} - {\text{tr}}({{\mathbf{A}}^2})} \right) = Q_A^{{\text{inc}}} + \frac{1}{2}P_A^2,
\end{equation}
where $P_A = \nabla\cdot\ib{u}$ is the velocity divergence. The discriminant in this case requires the addition of a divergence correction term to the incompressible discriminant $\Delta|_{P_A=0}=4Q_A^3+27R_A^2=0$,
\begin{equation}
\Delta  = 27R_A^2 + (4{P_A^3} - 18P{Q_A}){R_A} + (4Q_A^3 - {P_A^2}Q_A^2) = 0,
\end{equation}
thereby revealing a richer variety of turbulent flow topologies. Specifically, when $P_A>0$, the dividing line $P_AQ_A-R_A=0$ enters the $Q_A>0$, $R_A>0$ quadrant with a positive slope; when $P_A<0$, it enters the $Q_A>0$, $R_A<0$ quadrant with a negative slope. In the $Q_A>0$ region, this dividing line splits the single vortex-dominated regime of the incompressible case into two distinct topological sub-regions, as shown in Fig. 1 of \cite{benellaSelforganizationLocalStreamline2026}. Fig. \ref{Fig9} shows the joint PDF of $Q_A$-$R_A$ for the supersonic run M2H0.05 at $t=15$.

Following the method of \cite{benellaSelforganizationLocalStreamline2026}, we partition $P_A = \nabla\cdot{\ib{u}}$ by probability into three characteristic regimes: the left tail of 5\% ($P_A<0$, strong compression), the central 90\% ($P_A\sim0$, nearly incompressible), and the right tail of 5\% ($P_A>0$, strong dilation), and within each regime we select the 5\% of data points closest to the median of $P_A$ within that regime. Fig. \ref{Fig9}(a) shows the 1D PDF of $P_A/\sqrt{\langle|{\mathbf{S}}|^2\rangle}$ for M2H0.05 at $t=15$, with the medians of the three subsets being $-0.957$, $0.063$, and $0.547$, respectively. Fig. \ref{Fig9}(b)–(d) display the joint probability density distributions of the corresponding subsets in the compressible $Q_A$–$R_A$ plane.

Fig. \ref{Fig9}(b) shows that in strongly compressed turbulence, intense strain stretching drives the distribution toward the $Q_A<0$ region, narrowing the head of the teardrop and thickening its tail, indicating a stronger tendency for sheet-like structures. Panel (c) corresponds to the weakly compressed regime, where the $Q_A$–$R_A$ distribution exhibits a standard teardrop shape with a still-prominent head, but slightly broader than that for incompressible turbulence. Panel (d) shows the result for strong expansion, where the teardrop is visibly deformed: the head is greatly enhanced while the tail weakens, reflecting reduced strain and enhanced rotation. Thus, strong compression suppresses rotation, whereas strong expansion promotes it.

The above results indicate that in supersonic turbulence, compressibility breaks the strong constraint $\nabla\cdot\ib{u}=0$ and the streamline topology accordingly expands from the 4 classes of the incompressible case to 8 classes in the compressible regime \citep{benellaSelforganizationLocalStreamline2026}. The sign of $P_A$ determines whether a local fluid element tends toward volume compression ($P_A<0$, $Q_A$ depressed, strain-dominated) or volume expansion ($P_A>0$, $Q_A$ elevated, vortex-dominated). 

\subsection{Influence of the Hall Effect on the Turbulent Dynamo Efficiency}
\begin{figure}
\centering
\includegraphics[width=0.5\textwidth]{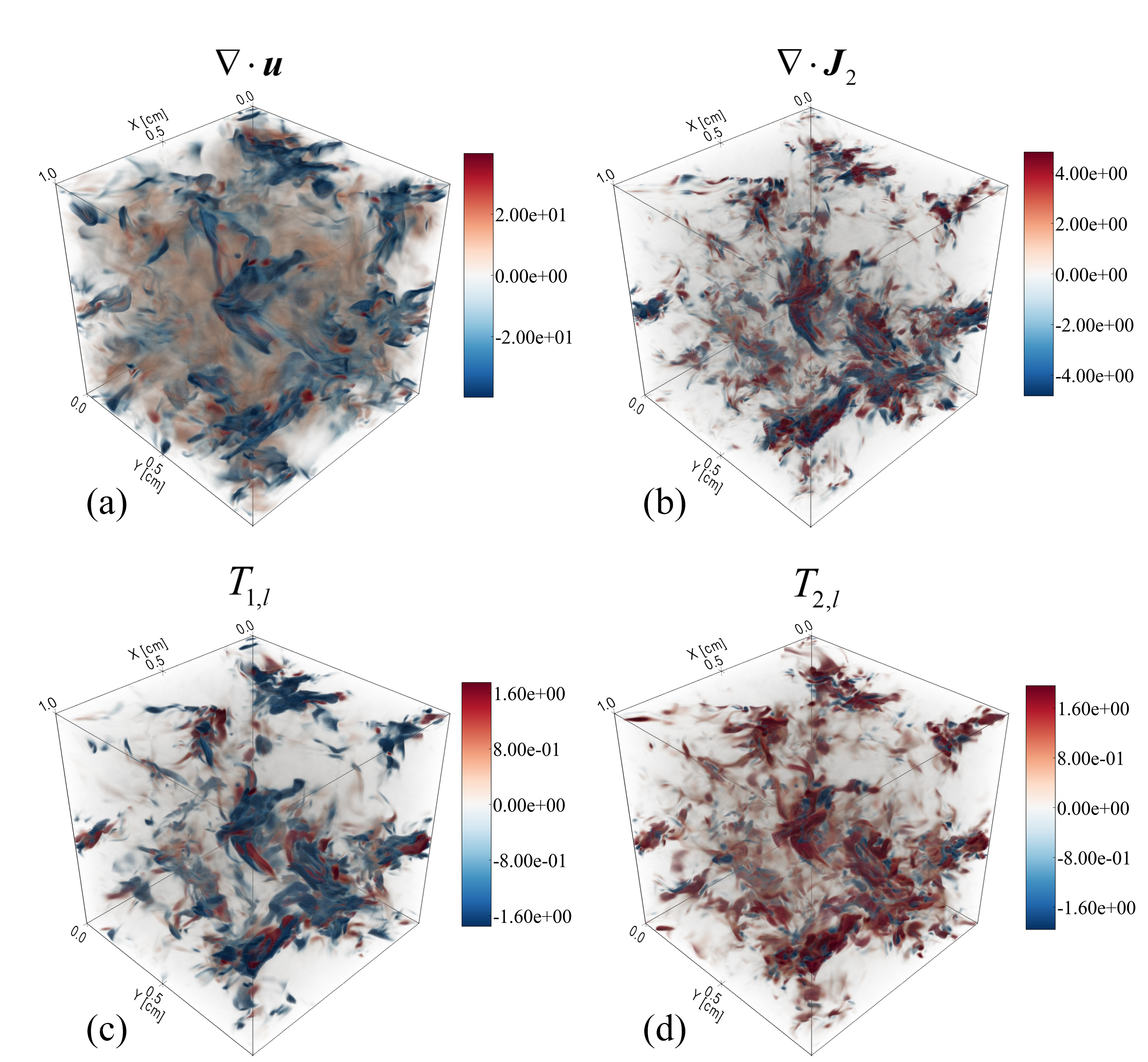}
\caption{3D renderings for case M2H0.05 at $t=15$, $1/l=256$: (a) $\nabla\cdot\ib{u}$, (b) $\nabla\cdot\ib{J}_2$, (c) $T_{1,l}$, (d) $T_{2,l}$.
\label{Fig10}}
\end{figure}

As shown in Fig. \ref{fig2}(d), in the compressible regime, the field-line compression term $T_{1,l}$ is no longer negligible. Hence, the influence of the Hall effect on the turbulent dynamo efficiency becomes highly complex. Fig. \ref{Fig10} presents a 3D rendering of the individual terms for case M2H0.05 at $t=15$ and $1/l=256$, where $\ib{J}_2$ is the Hall correction to the field-line stretching term (manifested as a spatial transport term). 

Most terms show a clear dependence on $\nabla\cdot\ib{u}$, especially $T_{1,l}$. This is expected: in compressible turbulence, extreme events such as shocks cluster in regions of strong divergence, and $T_{1,l}$ is directly proportional to $\nabla\cdot\ib{u}$, hence the comparatively strong correlation. To quantify this, we compute the Pearson correlation coefficients, with results summarized in Tab. \ref{tab2}.

\begin{deluxetable*}{ccccc}
\tablewidth{0pt}
\tablecaption{Pearson correlation coefficients among various physical quantities for case M2H0.05 at $t=15$, $1/l=256$. The first three partitions follow \cite{benellaSelforganizationLocalStreamline2026}: strongly compressed, weakly compressed, and strongly expanded regions; the last covers all regions. \label{tab2}}
\tablehead{
\colhead{Variables} & \colhead{$P_A<0$} & \colhead{$P_A\sim0$} & \colhead{$P_A>0$} & \colhead{Overall}
}
\startdata                 
$\nabla\cdot\ib{u}$   vs. $\nabla\cdot\ib{J}_2$   & -0.08 & 0.00  & -0.07 & -0.10 \\
$\nabla\cdot\ib{u}$   vs. $\nabla\cdot\ib{J}_l^B$ & 0.05  & 0.00  & 0.06  & 0.09  \\
$\nabla\cdot\ib{u}$   vs. $T_{1,l}$               & -0.29 & -0.07 & -0.33 & -0.44 \\
$\nabla\cdot\ib{u}$   vs.  $T_{2,l}$              & 0.04  & 0.00  & 0.21  & 0.06  \\
$\nabla\cdot\ib{J}_2$ vs. $T_{1,l}$               & 0.48  & -0.01 & 0.31  & 0.36  \\
$\nabla\cdot\ib{J}_2$ vs. $T_{2,l}$               & 0.42  & 0.26  & 0.05  & 0.31  \\
$\nabla\cdot\ib{J}_l^B$ vs. $T_{1,l}$             & -0.35 & -0.02 & -0.37 & -0.27 \\
$\nabla\cdot\ib{J}_l^B$ vs. $T_{2,l}$             & -0.12 & 0.02  & 0.25  & -0.01
\enddata
\end{deluxetable*}

The table also includes the MHD spatial transport term $\nabla\cdot\ib{J}_l^B$, which is not shown in Fig. \ref{Fig10}. The compression rate $\nabla\cdot\ib{u}$ shows almost no correlation with either the Hall or the MHD spatial transport term across all partitions. By contrast, it is strongly negatively correlated with $T_{1,l}$ in strongly compressed, strongly expanded, and all regions, indicating that the compression significantly enhances the magnetic energy. A notable positive correlation between $\nabla\cdot\ib{u}$ and $T_{2,l}$ appears only in strongly expanded regions, suggesting that the fluid expansion tends to stretch magnetic field lines along the field direction.

Turning to the relationship between spatial transport terms and magnetic energy production terms, we first examine the Hall transport term $\nabla\cdot\ib{J}_2$. It exhibits a large positive correlation with the field-line compression term $T_{1,l}$ in all regions except the weakly compressed one, implying that the Hall effect significantly suppresses $T_{1,l}$ there. In the weakly compressed region, $T_{1,l}$ fluctuates around zero and struggles to show strong correlations. With the field-line stretching term $T_{2,l}$, $\nabla\cdot\ib{J}_2$ also displays a large positive correlation everywhere except in the strongly expanded region, again indicating suppression; moreover, the suppression of $T_{2,l}$ by the Hall effect becomes pronounced with increasing compression. Overall, the Hall effect thus suppresses both magnetic energy production terms $T_{1,l}$ and $T_{2,l}$. The MHD spatial transport term $\nabla\cdot\ib{J}_l^B$ shows correlations with $T_{1,l}$ and $T_{2,l}$ opposite in sign to those of the Hall term, but their magnitudes are much smaller and can be considered weak.

Understanding the influence of the Hall effect on the compressible turbulent dynamo is a complex task, as the dynamo behaves fundamentally differently under different degrees of compression. This work presents only exploratory verification. The results show that the Hall effect still exerts an overall suppressing influence on the two magnetic energy production terms, $T_{1,l}$ and $T_{2,l}$, following the same mechanism as in the incompressible turbulent dynamo: the Hall effect transports magnetic energy away from regions of high dynamo efficiency toward regions of low efficiency, primarily through the spatial transport term, thereby suppressing the dynamo efficiency.

\section{Conclusion}
In this work, we first compared the shell-to-shell and coarse-graining methods and clarified the physical interpretation of coarse-grained energy transfers. The two methods are equivalent at the level of volume-integrated budgets, but their differences can be summarized as follows. First, the shell-to-shell method focuses on energy transfer between Fourier shells and provides only shell-integrated statistics, whereas the coarse-graining method can provide pointwise spatial distributions. Second, the coarse-graining method provides a more detailed decomposition of the energy budget, clearly distinguishing physical mechanisms such as spatial transport and cascade terms, while the shell-to-shell method primarily concerns the cascade term.  Third, the coarse-graining method allows different filter kernels for different purposes, whereas the shell-to-shell method requires a sharp-spectral filter. Fourth, the shell-to-shell method relies on periodic boundary conditions, whereas the coarse-graining method does not, and therefore has a wider range of applicability.

Based on the coarse-graining method, we studied the influence of the Hall effect on small-scale turbulent dynamos. For the subsonic dynamo, Hall parameter values below 0.1 weakly affect the growth rate and the saturated magnetic-to-kinetic energy ratio, while the turbulent dynamo efficiency is significantly suppressed at a Hall parameter of 0.1. The Hall effect leaves the velocity-field topology essentially unchanged, but it substantially alters the magnetic-field topology. It introduces an additional nonlinearity that can amplify current structures without a corresponding increase in the local magnetic strain, shifting the magnetic energy topology toward the $Q_J$ axis and concentrating magnetic energy into strong-current regions. Moreover, the Hall effect alters the advecting velocity in the magnetic field evolution equation, yielding a broader teardrop-shaped distribution at small scales while leaving large scales unchanged. This indicates that the Hall effect converts small-scale current sheets into tubular current filaments while preserving large-scale current sheets, consistent with previous findings.

The Hall cascade exhibits a bidirectional character: a forward cascade at small scales and an inverse cascade at larger scales, with current-dominated regions reversing first. Overall, magnetic energy is redistributed away from the Hall scale, and the energy retained at large scales tends to promote the dynamo. By contrast, the spatial transport term acts in the opposite direction: the Hall spatial transport term $\nabla\cdot\ib{J}_2$ is strongly positively correlated with the field-line stretching term $T_{2,l}$, transferring magnetic energy away from strong-stretching regions toward weak-stretching regions. This mechanism effectively suppresses the dynamo efficiency and has been verified across scales and evolutionary times. Finally, using the method of \cite{benellaSelforganizationLocalStreamline2026}, we briefly examined the Hall effect on supersonic turbulent dynamos. Across turbulent regions of different compression, the Hall spatial transport term consistently transfers magnetic energy from regions of high dynamo efficiency to low-efficiency regions, a pattern that holds for both $T_{1,l}$ and $T_{2,l}$.

In realistic astrophysical plasmas, the Hall parameter generally increases with decreasing density, while the collisional mean free path becomes longer. When the mean free path becomes comparable to the system scale, pressure anisotropy and other kinetic effects arise, further complicating the dynamo mechanism. The present results apply to the Hall-MHD regime in which Hall effects are important but the plasma remains sufficiently collisional for a fluid description. Future work should extend these studies to collisionless kinetic plasma simulations, including pressure anisotropy and wave-particle interactions, to assess how they modify the Hall suppression of small-scale dynamos.

\begin{acknowledgments}
This work was supported by the National Natural Science Foundation of China (Grant Nos. 12675307, 12475252, and 12305259), the Natural Science Foundation of Hunan Province, China (Grant Nos. 2025JJ20007, 2026JJ20016).

\end{acknowledgments}

\begin{contribution}
\textbf{Bo Zeng}: Formal analysis (lead), writing (lead). \textbf{Zehao Chen}: Software (lead). \textbf{Ze Li}: Methodology. \textbf{Bihao Xu}: Software. \textbf{Ziqi Zhao}: Methodology. \textbf{Hanghang Ma}: Software, writing. \textbf{Guobo Zhang}: Funding acquisition, investigation. \textbf{Yanyun Ma}: Formal analysis. \textbf{Xiaohu Yang}: Project administration, conceptualization (lead), writing (lead), funding acquisition.


\end{contribution}

%

\software{Athena++}



\appendix

\section{Effects of hyper-resistivity}
The Hall effect is dispersive, and whistler waves have phase velocities that grow with wavenumber ($\omega \propto k^2$). The magnetic energy then piles up at small scales in simulations, because the physical resistivity is too weak to dissipate it there. This leads to the numerical instability \citep{iwasakiComparativeAnalysisHall2025}, and some form of small-scale dissipation is therefore required, regardless of the numerical method. Pseudo-spectral codes achieve this through truncation of the highest-wavenumber modes, together with explicit viscous and resistive terms \citep{gomezHallmagnetohydrodynamicSmallscaleDynamos2010, benellaSelforganizationLocalStreamline2026}. Two options are used in finite-volume codes: the Hall-HLL Riemann solver \citep{lesurThanatologyProtoplanetaryDiscs2014, marchandImpactHallEffect2019} or an explicit hyper-resistivity term \citep{birnGeospaceEnvironmentalModeling2001}. \cite{iwasakiComparativeAnalysisHall2025} compared the two options and found the hyper-resistivity approach to be more accurate and more stable. It is therefore the recommended choice. We adopt this approach with a coefficient of 0.03, the minimum value supported by their stability analysis.

The hyper-resistivity correction, however, introduces a high-order artificial dissipation into the system, which appears in the coarse-grained equation as $D_l^H$. When the filter scale is taken to its smallest value, the terms in the coarse-grained equation take on the meaning of global system quantities: $\langle T_{2,l}\rangle$ represents the field-line stretching of the whole system, and $\langle D_l^B\rangle$ the global Ohmic dissipation. Our statistics show that in the saturated stage (t=15) of M0.2H0.1, the hyper-resistive dissipation accounts for around 73.5\% of the Ohmic dissipation. It would thus appear that the introduction of the hyper-resistivity term changes the effective magnetic Reynolds number Rm of the system and affects the dynamo performance.

We noticed that in M0.2H0.05, the hyper-resistive dissipation at the saturated stage is about 48.5\% of the Ohmic dissipation, while the growth rate is not significantly affected compared with the M0.2H0 case. To investigate this issue, we have added a supplementary simulation, M0.2H0.05-2, whose parameters are identical to that of M0.2H0.05 except that the hyper-resistivity coefficient is set to 0.06. A comparison between M0.2H0.05-2 and M0.2H0.1 can therefore determine whether the reduced growth rate is due to the Hall effect or to the introduction of hyper-resistivity.

\begin{figure}
\centering
\includegraphics[width=0.5\textwidth]{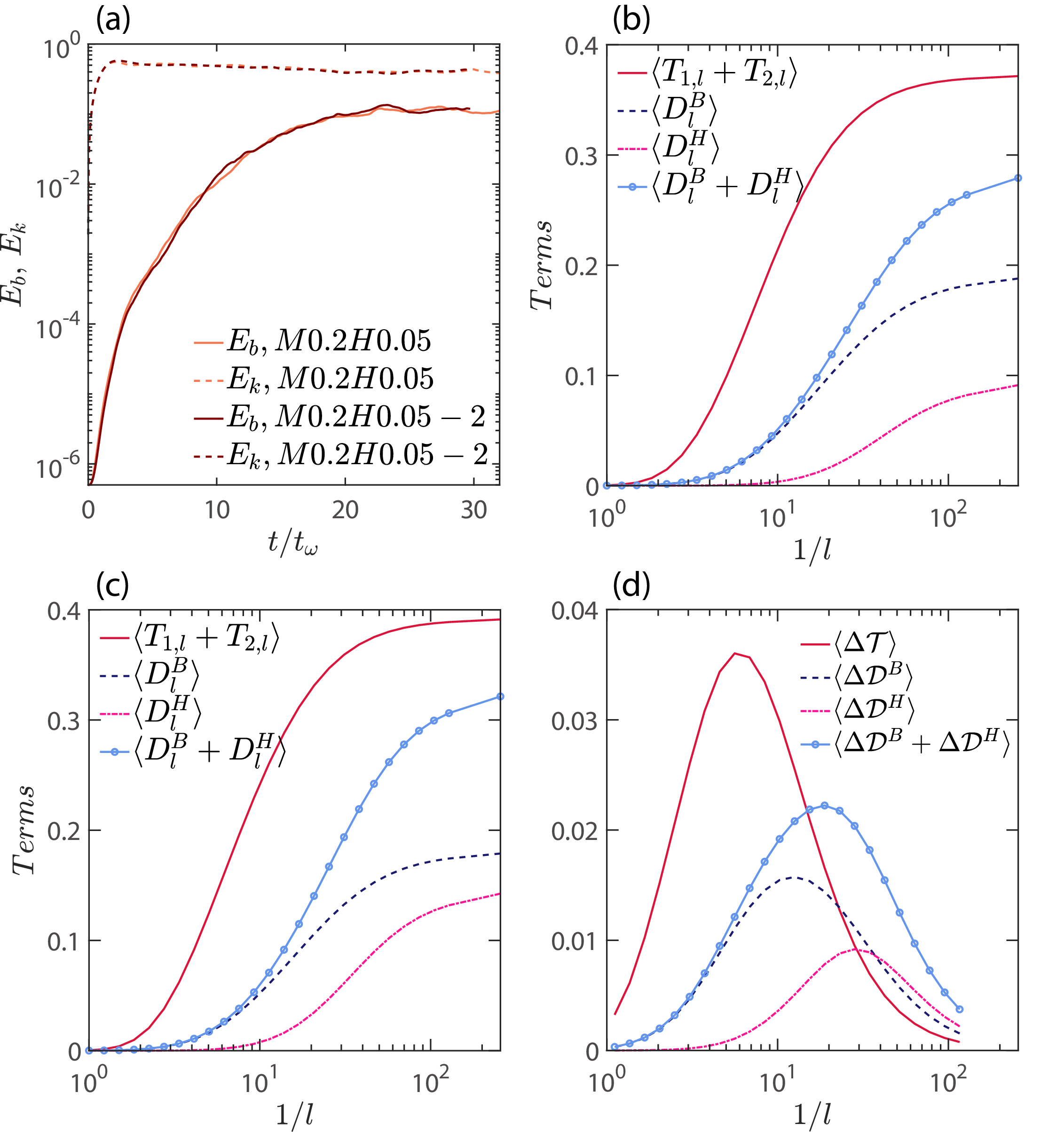}
\caption{(a) Evolution of the kinetic and magnetic energies for cases of M0.2H0.05 and M0.2H0.05-2. (b) and (c) show the coarse-grained magnetic energy budgets as functions of the filter scale at $t = 15$ for M0.2H0.05 and M0.2H0.05-2, respectively. (d) The shell-resolved magnetic energy budgets for case of M0.2H0.05.
\label{figA1}}
\end{figure}

The energy evolution and the scale-by-scale coarse-grained budget of M0.2H0.05 and M0.2H0.05-2 in the saturated stage are shown in Fig. \ref{figA1}. Fig. \ref{figA1}(a) shows that the magnetic energy growth rate and the saturation level of M0.2H0.05-2 are almost identical to those of M0.2H0.05. The hyper-resistive dissipation can thus reach the same order as the Ohmic dissipation without significantly affecting the dynamo properties. The degraded dynamo performance of M0.2H0.1 is still caused by the redistribution of magnetic energy due to the Hall spatial transport term. Fig. \ref{figA1}(b) and (c) show the scale-by-scale coarse-grained budgets of M0.2H0.05 and M0.2H0.05-2, respectively. It is similar to Fig. \ref{fig2}(b) and (d), except that the budget of the hyper-resistive dissipation is now included. With the doubled coefficient, the hyper-resistive dissipation in M0.2H0.05-2 rises to about 80\% of the Ohmic dissipation at saturation. At saturation, the global magnetic energy budget requires $\langle T_{1,l}\rangle + \langle T_{2,l}\rangle \approx \langle D_l^B\rangle + \langle D_l^H\rangle$. Without the hyper-resistive dissipation, the budget cannot be closed. The total dissipation reaches 75.1\% and 82.1\% of the magnetic energy production for M0.2H0.05 and M0.2H0.05-2 as the hyper-resistive dissipation is considered, respectively. The residual comes mainly from two sources of numerical error: the discretization error of the difference scheme, and the error associated with cell-centered and face-centered quantities when the magnetic field is exported. We note these error sources only for completeness and do not pursue a quantitative analysis of them here.

We next analyze why the hyper-resistive dissipation does not affect the properties of the turbulent dynamo. Since the field-line compression term $T_{1,l}$ is very small in M0.2H0.05, it is neglected in the following analysis. We start from the magnetic field evolution equation for incompressible turbulence and take the dot product of both sides with the large-scale magnetic field $\ib{B}_<$,
\begin{equation}
\begin{aligned}
\ib{B}_<\cdot\dfrac{{\rm D}\ib{B}}{{\rm D}t}&=\ib{B}_<\ib{B}:\nabla\ib{u}-\ib{B}_<\cdot\eta\nabla^2\ib{B}-\ib{B}_<\cdot\nabla\times(\eta_H\nabla^2\ib{j})\\
&=\mathcal{T}_l+\mathcal{D}_l^B+\mathcal{D}_l^H,
\end{aligned}
\label{eqA1}
\end{equation}
where $\mathcal{T}_l$, $\mathcal{D}_l^B$, and $\mathcal{D}_l^H$ differ from their counterparts $T_l$, $D_l^B$, and $D_l^H$ in the coarse-grained equation: they contain some terms that are classified as cascade terms in the coarse-grained equation, but they describe the budget of the large-scale magnetic energy more explicitly. Differencing between adjacent scales then yields the total magnetic energy budget at each scale, namely,

\begin{equation}
\begin{aligned}
\langle\Delta\mathcal{T}_m\rangle &=\langle\ib{B}_m\ib{B}:\nabla\ib{u} \rangle\\
\langle\Delta\mathcal{D}_m^B\rangle &=\langle-\ib{B}_m\cdot\eta\nabla^2\ib{B} \rangle\\
\langle\Delta\mathcal{D}_m^H\rangle &=\langle-\ib{B}_m\cdot\nabla\times(\eta_H\nabla^2\ib{j}) \rangle,
\end{aligned}
\label{eqA2}
\end{equation}
where the subscript $m$ denotes the $m$-th Fourier shell. The above equation gives the net magnetic energy budget of shell $m$, as shown in Fig. \ref{figA1}(d). It can be seen that magnetic energy production far exceeds dissipation for $1/l < 20$, whereas dissipation dominates for $1/l > 20$. The peak of the hyper-resistive dissipation lies at a smaller scale than that of the Ohmic dissipation. Intuitively, the hyper-resistive dissipation should reach a maximum value at the grid cutoff $k_{\max}$, while in practice it reaches its maximum at $1/l \approx 50$. This is because below the resistive scale the magnetic energy spectrum decays rapidly: the magnetic energy at larger $1/l$ is too small for the hyper-resistive dissipation to keep growing, and its spectrum turns over before reaching $k_{\max}$. The dynamo properties depend on the magnetic energy production at intermediate and large scales and on the Ohmic dissipation at the resistive scale, whereas the hyper-resistive dissipation becomes significant only at smaller scales and hardly affects the dynamo process.

It is worth noting that, according to classical incompressible turbulence theory \citep{batchelorTheoryHomogeneousTurbulence1953}, the magnetic diffusion scale can be written as $l_\eta \sim l_\nu \mathrm{Pm}^{-1/2} \sim L\,\mathrm{Re}^{-3/4}\mathrm{Pm}^{-1/2} \sim 0.004 \approx 1/256$, and some dynamo studies set parameters according to the relation \citep{achikanathchirakkaraCriticalMagneticReynolds2024}. However, \citet{krielFundamentalScalesKinematic2022} showed that the relation is only a scaling law, and its prefactor can differ by an order of magnitude.

\section{Effects of numerical resolution}
In supersonic turbulence, a substantial fraction of the kinetic energy is concentrated in small-scale shock structures, whose thickness is set by the grid scale rather than by any physical scale. The dissipation associated with these shocks therefore acts at the grid scale and can encroach on the inertial range, so a well-separated inertial range in supersonic turbulence requires higher grid resolution. The $k^{-2}$ Burgers spectrum in Fig. 1(d) demonstrates the existence of an inertial range in the M2H0.05 case, extending over approximately $k = 10-100$. Whether this range is resolution-dependent, and what the implications are for the main conclusions of the paper, are examined in this appendix. 

To quantify the extent of the inertial range, we adopt the spectral convergence criterion proposed by \cite{krielFundamentalMHDScales2025}, namely the characteristic scales: the viscous scale $k_\nu(t)$, the magnetic resistivity scale $k_\eta(t)$. These quantities are calculated as follows:
\begin{equation}
\begin{aligned}
  &k_\nu(t)={\rm argmin}_k\left[\mathcal{I}\{|{\rm Re}(k, t)-1|\}\right]\\
  &k_\eta(t)={\rm argmax}_k\left[\mathcal{I}\{|E_{\rm cur}(k, t)\}\right],
\end{aligned}
\label{eqB3}
\end{equation}
where $\mathcal{I}\{h(k)\}$ denotes the continuous piecewise cubic polynomial (spline) interpolation of $h(k)$, $E_{\rm cur}$ is the current-density power spectrum, and, 
\begin{equation}
\begin{aligned}
  &{\rm Re}(k, t) = \dfrac{u_{\rm turb}(k, t)}{\nu k}\\
  &u_{\rm turb}(k, t)=\left(\dfrac{2}{\rho_0}\int_k^\infty E_{\rm kin}(k',t)dk'\right)^{1/2}.
\end{aligned}
\end{equation}

\begin{figure}
\centering
\includegraphics[width=0.5\textwidth]{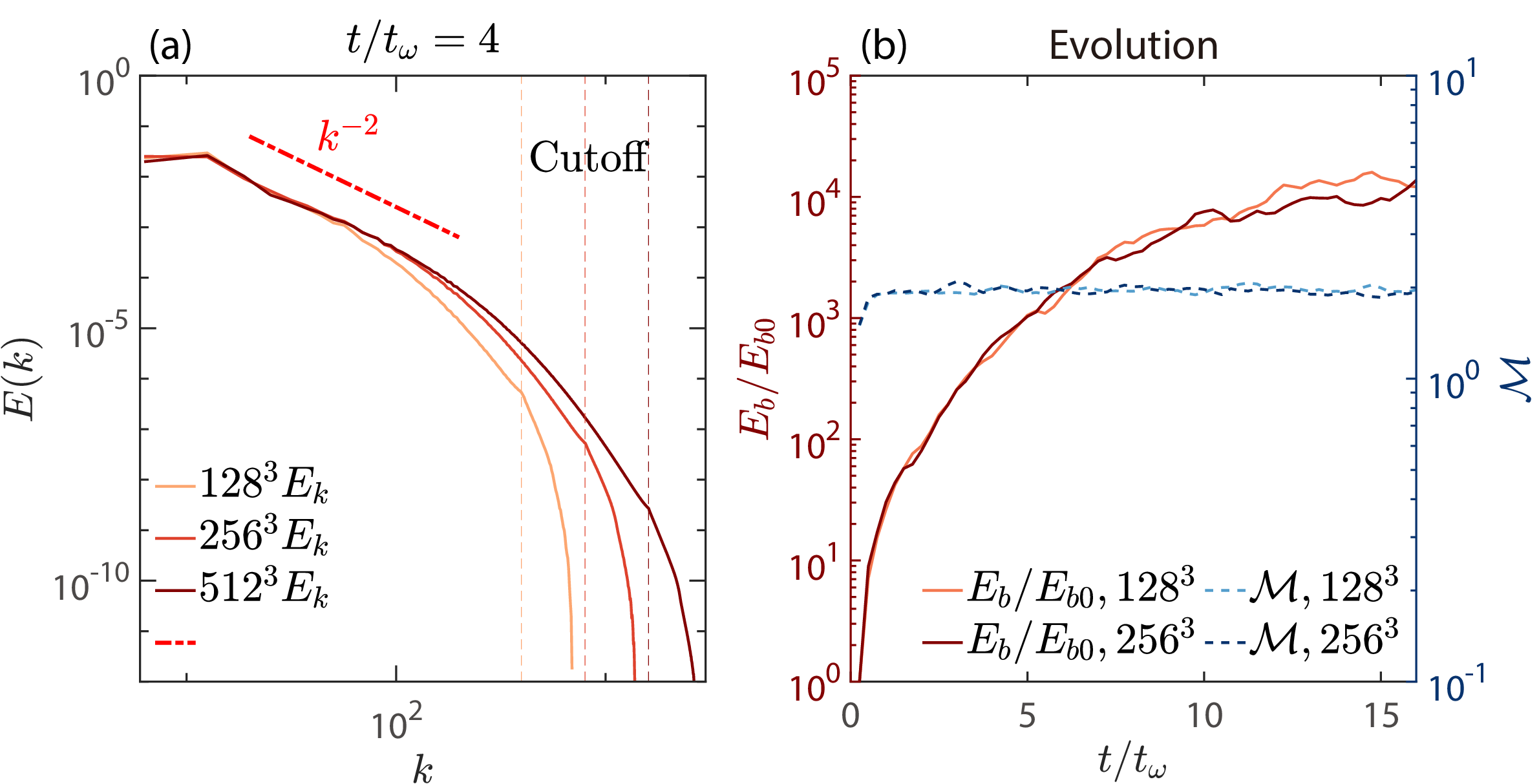}
\caption{(a) Comparison of the energy spectra of M2H0.05\_128, M2H0.05, and M2H0.05\_512 at $t/t_\omega = 4$. (b) Growth of the magnetic energy and evolution of the Mach number in M2H0.05\_128 and M2H0.05.
\label{figA2}}
\end{figure}

Based on the M2H0.05 case, we performed two additional simulations at resolutions of $128^3$ and $512^3$, named M2H0.05\_128 and M2H0.05\_512. Owing to the large computational cost, the M2H0.05\_512 run was stopped at $t/t_\omega = 4$, by which time the turbulence is already well developed. The results are shown in Fig. \ref{figA2}.

From Fig. \ref{figA2}(a), the inertial ranges of the 256$^3$ and 512$^3$ runs appear nearly converged, whereas the dissipation ranges still differ noticeably, consistent with previous studies \citep{federrathComparingStatisticsInterstellar2010}. The width of the inertial range, however, is clearly not yet fully converged. We therefore perform a quantitative analysis using Eq. (\ref{eqB3}), with the results listed in Tab. \ref{tab3}. For the kinetic energy spectrum, the inertial range ends at a wavenumber below $k_\nu$: in Fig. \ref{figA2}(a), the inertial ranges of the 256$^3$ and 512$^3$ runs extend at most to $k$ of order $10^2$, whereas the measured $k_\nu$ are 212.66 and 240.22, respectively, as expected. Meanwhile, the difference between the 128$^3$ and 256$^3$ runs is significantly larger than that between the 256$^3$ and 512$^3$ runs, especially for the resistive scale $k_\eta$. We therefore conclude that the inertial range at 256$^3$ is not yet fully converged, but is already close to convergence, similar to the findings of \cite{krielFundamentalMHDScales2025}.

\begin{deluxetable*}{ccccc}
\tablewidth{0pt}
\tablecaption{Comparison of the dynamo properties of runs at different resolutions at $t/t_\omega=4$, $1/l=256$. \label{tab3}}
\tablehead{
\colhead{Parameters} & M2H0.05\_128 & M2H0.05 & M2H0.05\_512
}
\startdata 
\hline
$k_\nu$ & 167.77 & 212.66 & 240.22 \\
$k_\eta$ & 110.42 & 144.57 & 158.72 \\
$\nabla\cdot\ib{u}$ vs. $\nabla\cdot\ib{J}_2$ & -0.01 & 0.00 & 0.01 \\
$\nabla\cdot\ib{u}$ vs. $\nabla\cdot\ib{J}_l^B$ & 0.03 & 0.02 & 0.02 \\
$\nabla\cdot\ib{u}$ vs. $T_{1,l}$ & -0.31 & -0.18 & -0.29 \\
$\nabla\cdot\ib{u}$ vs. $T_{2,l}$ & -0.06 & -0.01 & 0.03 \\
$\nabla\cdot\ib{J}_2$ vs. $T_{1,l}$ & 0.10 & 0.19 & 0.09 \\
$\nabla\cdot\ib{J}_2$ vs. $T_{2,l}$ & 0.10 & 0.23 & 0.30 \\
$\nabla\cdot\ib{J}_l^B$ vs. $T_{1,l}$ & -0.15 & -0.20 & -0.13 \\
$\nabla\cdot\ib{J}_l^B$ vs. $T_{2,l}$ & -0.06 & -0.07 & 0.00 \\
\hline
\enddata
\end{deluxetable*}

We next investigate whether such partial convergence affects the properties of the turbulent dynamo. The dynamo growth rate and saturated magnetic-energy level already show good agreement between the $128^3$ and $256^3$ runs, consistent with \cite{chirakkaraComparisonTurbulentDynamo2025a}, suggesting that the basic dynamo properties are robust over this resolution range. Given its computational cost, the short $512^3$ run is used specifically to assess spectral convergence and the robustness of the higher-order diagnostics at $t/t_\omega=4$, rather than to repeat the full time-evolution comparison. Tab. \ref{tab3} compares the resulting overall correlation coefficients with those in Tab. \ref{tab2}. For example, the positive correlation between $\nabla\cdot\ib{J}_2$ and $T_{2,l}$ is comparatively pronounced among the Hall-transport-related correlations in Tab. \ref{tab3}, while $\nabla\cdot\ib{u}$ and $T_{1,l}$ exhibit a relatively strong negative correlation compared with the other pairs involving $\nabla\cdot\ib{u}$. Although the magnitudes of some coefficients vary with resolution, the signs of these key correlations are preserved, and the qualitative behavior is consistent with Tab. \ref{tab2}. These results therefore support the robustness of our main qualitative conclusions within the range of diagnostics examined here, even though the width of the inertial range in the supersonic $256^3$ simulation is not yet fully converged.

\section{Analytical interpretation of the Hall spatial-transport suppression}
The notation in this section follows Section 3.6, including the classification and magnitude ordering of the eigenvalues. Here, we analytically explain why the positive correlation between the Hall spatial-transport term and the magnetic field-line stretching term implies the suppression of turbulent dynamo action by Hall transport. For simplicity, we present the derivation in the limit $l\to0$; the underlying reasoning is analogous when filtering is applied. Neglecting the magnetic resistivity and taking the material derivative along the electron velocity $\ib{u}_{\rm eff}$, we write the induction equation as 
\begin{equation}
\begin{aligned}
  \left.\dfrac{{\rm D}\ib{B}}{{\rm D}t}\right|_{u_e}
  = \mathbf{A}\cdot\ib{B}-\varepsilon\,\mathbf{L}\cdot\ib{B}.
\end{aligned}
\end{equation}

Eq. (\ref{eq34}) can be recast in terms of the symmetric strain tensor $\mathbf{S}$. Neglecting the Hessian and dissipative terms gives
\begin{equation}
\begin{aligned}
\left.\frac{{\rm D}\mathbf{S}}{{\rm D}t}\right|_{u_e}
=-(\mathbf{S}^2+\mathbf{\Omega}^2)-\varepsilon\,\ib{j}\cdot\nabla\mathbf{S}.
\end{aligned}
\end{equation}

Defining $\Psi=\ib{B}\ib{B}:\mathbf{S}$ and $\Phi=\ib{B}\ib{B}:\mathbf{L}^{\mathrm{sym}}$, the evolution of $\Psi$ can be written as, 
\begin{equation}
\begin{aligned}
\left.\frac{{\rm D}\Psi}{{\rm D}t}\right|_{\ib{u}_e}
&=2(\mathbf{S}\cdot\ib{B})\cdot\left.\frac{{\rm D}\ib{B}}{{\rm D}t}\right|_{\ib{u}_e}
+\ib{B}\ib{B}:\left.\frac{{\rm D}\mathbf{S}}{{\rm D}t}\right|_{\ib{u}_e}\\
&=(\mathbf{A}\cdot\ib{B})^2-2\varepsilon X_{\Psi}-2\varepsilon(\mathbf{S}\cdot\ib{B})\cdot(\mathbf{L}^{\rm asym}\cdot\ib{B})-\varepsilon\ib{B}\ib{B}:(\ib{j}\cdot\nabla\mathbf{S}),
\label{eqPsi}
\end{aligned}
\end{equation}
where, 
\begin{equation}
\begin{aligned}
   X_{\Psi} = (\mathbf{S}\cdot
\ib{B})\cdot(\mathbf{L}^{\mathrm{sym}}\cdot\ib{B}).
\end{aligned}
\end{equation}

In Eq. (\ref{eqPsi}), $(\mathbf{A}\cdot\ib{B})^2$ is the self-amplification of field-line stretching, i.e., the squared stretching rate of the magnetic field by the full velocity gradient, which is always nonnegative; $ X _\Psi$ measures the alignment between strain stretching and current-gradient stretching, so that $-2\varepsilon  X _\Psi$ is the Hall correction to the stretching rate; $-2\varepsilon(\mathbf{S}\cdot\ib{B})\cdot(\mathbf{L}^{\mathrm{asym}}\cdot \ib{B})$ is the coupling to the antisymmetric current gradient, which has no definite sign; and $-\varepsilon\ib{B}\ib{B}:(\ib{j}\cdot\nabla\mathbf{S})$ is the frame-advection correction arising from evaluating the material derivative of $\mathbf{S}$ along $\ib{u}_e$ rather than along $\ib{u}$.

We next focus on $ X _\Psi$. In regions where $T_{2,l}$ is large, $\Psi=T_{2,l}$ is also large. As shown in Figs. \ref{Fig7} and \ref{Fig8}, $\Phi$ is also statistically large. The magnetic field is then nearly parallel to $\ib{e}_{S1}$, i.e., $\ib{B}\approx b_{S1}\ib{e}_{S1}$. We have $ X_{\Psi}=\lambda_{S1}(\ib{B}\cdot\mathbf{L}^{\rm sym}\cdot\ib{B})=\lambda_{S1}\Phi$. Substituting this back into Eq. (\ref{eqPsi}) gives,
\begin{equation}
\begin{aligned}
\left.\frac{{\rm D}\Psi}{{\rm D}t}\right|_{\ib{u}_e}
&=-2\varepsilon\lambda_{S1}\Phi +  R_\Psi,
\end{aligned}
\end{equation}
where $ R _\Psi$ collects the remaining terms. Since $\varepsilon>0$, $\lambda_{S1}>0$, and $\Phi$ is statistically large, ${\rm D}\Psi/{\rm D}t$ is statistically suppressed. The suppression is proportional to the Hall coefficient $\varepsilon$. Thus the Hall spatial-transport contribution tends to reduce the efficiency of the field-line stretching term at first order. Since the magnetic energy production is dominated by these strong-stretching regions, this first-order reduction of their stretching efficiency directly lowers the growth rate of the magnetic energy. The positive correlation between the Hall spatial-transport term and the field-line stretching term therefore implies that the Hall effect suppresses the turbulent dynamo efficiency.

\bibliography{mybib}{}

\begin{thebibliography}{}
\expandafter\ifx\csname natexlab\endcsname\relax\def\natexlab#1{#1}\fi
\providecommand{\url}[1]{\href{#1}{#1}}
\providecommand{\dodoi}[1]{doi:~\href{http://doi.org/#1}{\nolinkurl{#1}}}
\providecommand{\doeprint}[1]{\href{http://ascl.net/#1}{\nolinkurl{http://ascl.net/#1}}}
\providecommand{\doarXiv}[1]{\href{https://arxiv.org/abs/#1}{\nolinkurl{https://arxiv.org/abs/#1}}}

\bibitem[{R. Achikanath~Chirakkara {et~al.}(2025)Achikanath~Chirakkara,
  Federrath, \& Seta}]{chirakkaraComparisonTurbulentDynamo2025a}
Achikanath~Chirakkara, R., Federrath, C., \& Seta, A. 2025, \bibinfo{title}{A
  comparison of the turbulent dynamo in weakly collisional and collisional
  plasmas: {From} subsonic to supersonic turbulence,} Monthly Notices of the
  Royal Astronomical Society, 544, 764, \dodoi{10.1093/mnras/staf1664}

\bibitem[{R. Achikanath Chirakkara {et~al.}(2024)Achikanath Chirakkara, Seta,
  Federrath, \& Kunz}]{achikanathchirakkaraCriticalMagneticReynolds2024}
Achikanath Chirakkara, R., Seta, A., Federrath, C., \& Kunz, M.~W. 2024,
  \bibinfo{title}{Critical magnetic {Reynolds} number of the turbulent dynamo
  in collisionless plasmas,} Monthly Notices of the Royal Astronomical Society,
  528, 937, \dodoi{10.1093/mnras/stad3967}

\bibitem[{A. Alexakis \& S. Chibbaro(2022)Alexakis \&
  Chibbaro}]{alexakisLocalFluxesMagnetohydrodynamic2022}
Alexakis, A., \& Chibbaro, S. 2022, \bibinfo{title}{Local fluxes in
  magnetohydrodynamic turbulence,} Journal of Plasma Physics, 88, 905880515,
  \dodoi{10.1017/S0022377822001064}

\bibitem[{A. Alexakis {et~al.}(2007)Alexakis, Mininni, \&
  Pouquet}]{alexakisTurbulentCascadesTransfer2007}
Alexakis, A., Mininni, P.~D., \& Pouquet, A. 2007, \bibinfo{title}{Turbulent
  cascades, transfer, and scale interactions in magnetohydrodynamics,} New
  Journal of Physics, 9, 298, \dodoi{10.1088/1367-2630/9/8/298}

\bibitem[{H. Aluie(2011)Aluie}]{aluieCompressibleTurbulenceCascade2011}
Aluie, H. 2011, \bibinfo{title}{Compressible turbulence: {The} cascade and its
  locality,} Physical Review Letters, 106, 174502,
  \dodoi{10.1103/PhysRevLett.106.174502}

\bibitem[{H. Aluie(2013)Aluie}]{aluieScaleDecompositionCompressible2013}
Aluie, H. 2013, \bibinfo{title}{Scale decomposition in compressible
  turbulence,} Physica D: Nonlinear Phenomena, 247, 54,
  \dodoi{10.1016/j.physd.2012.12.009}

\bibitem[{H.
  Aluie(2017)Aluie}]{aluieCoarsegrainedIncompressibleMagnetohydrodynamics2017}
Aluie, H. 2017, \bibinfo{title}{Coarse-grained incompressible
  magnetohydrodynamics: {Analyzing} the turbulent cascades,} New Journal of
  Physics, 19, 025008, \dodoi{10.1088/1367-2630/aa5d2f}

\bibitem[{H. Aluie \& G.~L. Eyink(2010)Aluie \&
  Eyink}]{aluieScaleLocalityMagnetohydrodynamic2010}
Aluie, H., \& Eyink, G.~L. 2010, \bibinfo{title}{Scale locality of
  magnetohydrodynamic turbulence,} Physical Review Letters, 104, 081101,
  \dodoi{10.1103/PhysRevLett.104.081101}

\bibitem[{G.~K.
  Batchelor(1953)Batchelor}]{batchelorTheoryHomogeneousTurbulence1953}
Batchelor, G.~K. 1953, The theory of homogeneous turbulence (Cambridge
  university press)

\bibitem[{R. Beck {et~al.}(1996)Beck, Brandenburg, Moss, Shukurov, \&
  Sokoloff}]{beckGALACTICMAGNETISMRecent1996a}
Beck, R., Brandenburg, A., Moss, D., Shukurov, A., \& Sokoloff, D. 1996,
  \bibinfo{title}{{GALACTIC} {MAGNETISM}: {Recent} {Developments} and
  {Perspectives},} Annual Review of Astronomy and Astrophysics, 34, 155,
  \dodoi{10.1146/annurev.astro.34.1.155}

\bibitem[{S. Benella {et~al.}(2026)Benella, Quattrociocchi, Papini, Verdini,
  Landi, Marcucci, \& Consolini}]{benellaSelforganizationLocalStreamline2026}
Benella, S., Quattrociocchi, V., Papini, E., {et~al.} 2026,
  \bibinfo{title}{Self-organization of local streamline structures and energy
  transfer rate in compressible plasma turbulence,} The Astrophysical Journal
  Letters, 1001, L27, \dodoi{10.3847/2041-8213/ae5b81}

\bibitem[{R. Betchov(1956)Betchov}]{betchovInequalityConcerningProduction1956}
Betchov, R. 1956, \bibinfo{title}{An Inequality Concerning the Production of
  Vorticity in Isotropic Turbulence,} Journal of Fluid Mechanics, 1, 497,
  \dodoi{10.1017/S0022112056000317}

\bibitem[{J. Birn {et~al.}(2001)Birn, Drake, Shay, Rogers, Denton, Hesse,
  Kuznetsova, Ma, Bhattacharjee, Otto, \&
  Pritchett}]{birnGeospaceEnvironmentalModeling2001}
Birn, J., Drake, J.~F., Shay, M.~A., {et~al.} 2001, \bibinfo{title}{Geospace
  Environmental Modeling ({{GEM}}) Magnetic Reconnection Challenge,} Journal of
  Geophysical Research: Space Physics, 106, 3715, \dodoi{10.1029/1999JA900449}

\bibitem[{A. Bonafede {et~al.}(2010)Bonafede, Feretti, Murgia, Govoni,
  Giovannini, Dallacasa, Dolag, \& Taylor}]{bonafedeComaClusterMagnetic2010}
Bonafede, A., Feretti, L., Murgia, M., {et~al.} 2010, \bibinfo{title}{The
  {Coma} cluster magnetic field from {Faraday} rotation measures,} Astronomy
  and Astrophysics, 513, A30, \dodoi{10.1051/0004-6361/200913696}

\bibitem[{A.~F.~A. Bott {et~al.}(2021)Bott, Tzeferacos, Chen, Palmer, Rigby,
  Bell, Bingham, Birkel, Graziani, Froula, Katz, Koenig, Kunz, Li, Meinecke,
  Miniati, Petrasso, Park, Remington, Reville, Ross, Ryu, Ryutov, Séguin,
  White, Schekochihin, Lamb, \& Gregori}]{bottTimeresolvedTurbulentDynamo2021}
Bott, A. F.~A., Tzeferacos, P., Chen, L., {et~al.} 2021,
  \bibinfo{title}{Time-resolved turbulent dynamo in a laser plasma,}
  Proceedings of the National Academy of Sciences, 118, e2015729118,
  \dodoi{10.1073/pnas.2015729118}

\bibitem[{A.~F.~A. Bott {et~al.}(2022)Bott, Chen, Tzeferacos, Palmer, Bell,
  Bingham, Birkel, Froula, Katz, Kunz, Li, Park, Petrasso, Ross, Reville, Ryu,
  Séguin, White, Schekochihin, Lamb, \&
  Gregori}]{bottInsensitivityTurbulentLaserplasma2022}
Bott, A. F.~A., Chen, L., Tzeferacos, P., {et~al.} 2022,
  \bibinfo{title}{Insensitivity of a turbulent laser-plasma dynamo to initial
  conditions,} Matter and Radiation at Extremes, 7, 046901,
  \dodoi{10.1063/5.0084345}

\bibitem[{B.~J. Cantwell(1992)Cantwell}]{cantwellExactSolutionRestricted1992}
Cantwell, B.~J. 1992, \bibinfo{title}{Exact Solution of a Restricted Euler
  Equation for the Velocity Gradient Tensor,} Physics of Fluids A: Fluid
  Dynamics, 4, 782, \dodoi{10.1063/1.858295}

\bibitem[{C.~L. Carilli \& G.~B. Taylor(2002)Carilli \&
  Taylor}]{carilliClusterMagneticFields2002}
Carilli, C.~L., \& Taylor, G.~B. 2002, \bibinfo{title}{Cluster {Magnetic}
  {Fields},} Annual Review of Astronomy and Astrophysics, 40, 319,
  \dodoi{10.1146/annurev.astro.40.060401.093852}

\bibitem[{A. Casner {et~al.}(2018)Casner, Rigon, Albertazzi, Michel, Pikuz,
  Faenov, Mabey, Ozaki, Sakawa, Sano, Ballet, Tzeferacos, Lamb, Falize,
  Gregori, \& Koenig}]{casnerTurbulentHydrodynamicsExperiments2018}
Casner, A., Rigon, G., Albertazzi, B., {et~al.} 2018, \bibinfo{title}{Turbulent
  Hydrodynamics Experiments in High Energy Density Plasmas: {{Scientific}} Case
  and Preliminary Results of the {{TurboHEDP}} Project,} High Power Laser
  Science and Engineering, 6, e44, \dodoi{10.1017/hpl.2018.34}

\bibitem[{M.~S. Chong {et~al.}(1990)Chong, Perry, \&
  Cantwell}]{chongGeneralClassificationThreedimensional1990}
Chong, M.~S., Perry, A.~E., \& Cantwell, B.~J. 1990, \bibinfo{title}{A general
  classification of three-dimensional flow fields,} Physics of Fluids A: Fluid
  Dynamics, 2, 765, \dodoi{10.1063/1.857730}

\bibitem[{C.~B. Da~Silva \& J.~C.~F. Pereira(2008)Da~Silva \&
  Pereira}]{dasilvaInvariantsVelocitygradientRateofstrain2008}
Da~Silva, C.~B., \& Pereira, J. C.~F. 2008, \bibinfo{title}{Invariants of the
  Velocity-Gradient, Rate-of-Strain, and Rate-of-Rotation Tensors across the
  Turbulent/Nonturbulent Interface in Jets,} Physics of Fluids, 20, 055101,
  \dodoi{10.1063/1.2912513}

\bibitem[{G. Dar {et~al.}(2001)Dar, Verma, \&
  Eswaran}]{darEnergyTransferTwodimensional2001}
Dar, G., Verma, M.~K., \& Eswaran, V. 2001, \bibinfo{title}{Energy Transfer in
  Two-Dimensional Magnetohydrodynamic Turbulence: {{Formalism}} and Numerical
  Results,} Physica D: Nonlinear Phenomena, 157, 207,
  \dodoi{10.1016/S0167-2789(01)00307-4}

\bibitem[{K.
  Deguchi(2022)Deguchi}]{deguchiSheardrivenHallmagnetohydrodynamicDynamos2022}
Deguchi, K. 2022, \bibinfo{title}{Shear-driven hall-magnetohydrodynamic
  dynamos,} Journal of Fluid Mechanics, 932, A46, \dodoi{10.1017/jfm.2021.933}

\bibitem[{J.~A. Domaradzki \& R.~S. Rogallo(1990)Domaradzki \&
  Rogallo}]{domaradzkiLocalEnergyTransfer1990}
Domaradzki, J.~A., \& Rogallo, R.~S. 1990, \bibinfo{title}{Local Energy
  Transfer and Nonlocal Interactions in Homogeneous, Isotropic Turbulence,}
  Physics of Fluids A: Fluid Dynamics, 2, 413, \dodoi{10.1063/1.857736}

\bibitem[{V. Eswaran \& S. Pope(1988)Eswaran \&
  Pope}]{eswaranExaminationForcingDirect1988}
Eswaran, V., \& Pope, S. 1988, \bibinfo{title}{An Examination of Forcing in
  Direct Numerical Simulations of Turbulence,} Computers \& Fluids, 16, 257,
  \dodoi{10.1016/0045-7930(88)90013-8}

\bibitem[{G.~L. Eyink(1995)Eyink}]{eyinkLocalEnergyFlux1995}
Eyink, G.~L. 1995, \bibinfo{title}{Local energy flux and the refined similarity
  hypothesis,} Journal of Statistical Physics, 78, 335,
  \dodoi{10.1007/BF02183352}

\bibitem[{G.~L. Eyink(2005)Eyink}]{eyinkLocalityTurbulentCascades2005}
Eyink, G.~L. 2005, \bibinfo{title}{Locality of turbulent cascades,} Physica D:
  Nonlinear Phenomena, 207, 91, \dodoi{10.1016/j.physd.2005.05.018}

\bibitem[{C.
  Federrath(2016)Federrath}]{federrathMagneticFieldAmplification2016}
Federrath, C. 2016, \bibinfo{title}{Magnetic field amplification in turbulent
  astrophysical plasmas,} Journal of Plasma Physics, 82, 535820601,
  \dodoi{10.1017/S0022377816001069}

\bibitem[{C. Federrath {et~al.}(2011)Federrath, Chabrier, Schober, Banerjee,
  Klessen, \& Schleicher}]{federrathMachNumberDependence2011}
Federrath, C., Chabrier, G., Schober, J., {et~al.} 2011, \bibinfo{title}{Mach
  {{Number Dependence}} of {{Turbulent Magnetic Field Amplification}}:
  {{Solenoidal}} versus {{Compressive Flows}},} Physical Review Letters, 107,
  114504, \dodoi{10.1103/PhysRevLett.107.114504}

\bibitem[{C. Federrath {et~al.}(2010)Federrath, Roman-Duval, Klessen, Schmidt,
  \& Mac~Low}]{federrathComparingStatisticsInterstellar2010}
Federrath, C., Roman-Duval, J., Klessen, R.~S., Schmidt, W., \& Mac~Low, M.-M.
  2010, \bibinfo{title}{Comparing the statistics of interstellar turbulence in
  simulations and observations: {Solenoidal} versus compressive turbulence
  forcing,} Astronomy and Astrophysics, 512, A81,
  \dodoi{10.1051/0004-6361/200912437}

\bibitem[{U. Frisch(1995)Frisch}]{frischTurbulenceLegacyKolmogorov1995}
Frisch, U. 1995, Turbulence: {{The}} Legacy of {{A}}.{{N}}. Kolmogorov, 1st
  edn. (Cambridge University Press), \dodoi{10.1017/CBO9781139170666}

\bibitem[{A. Gailitis {et~al.}(2000)Gailitis, Lielausis, Dement'ev, Platacis,
  Cifersons, Gerbeth, Gundrum, Stefani, Christen, Hänel, \&
  Will}]{gailitisDetectionFlowInduced2000}
Gailitis, A., Lielausis, O., Dement'ev, S., {et~al.} 2000,
  \bibinfo{title}{Detection of a {Flow} {Induced} {Magnetic} {Field}
  {Eigenmode} in the {Riga} {Dynamo} {Facility},} Physical Review Letters, 84,
  4365, \dodoi{10.1103/PhysRevLett.84.4365}

\bibitem[{K. Gao {et~al.}(2026)Gao, Jiang, Li, Yang, Zhou, Matthaeus, Oughton,
  \& Wan}]{gaoTopologicalDynamicCharacteristics2026}
Gao, K., Jiang, B., Li, C., {et~al.} 2026, \bibinfo{title}{Topological and
  dynamic characteristics in forced anisotropic magnetohydrodynamic
  turbulence,} Physics of Plasmas, 33, 032304, \dodoi{10.1063/5.0311372}

\bibitem[{D.~O. Gómez {et~al.}(2010)Gómez, Mininni, \&
  Dmitruk}]{gomezHallmagnetohydrodynamicSmallscaleDynamos2010}
Gómez, D.~O., Mininni, P.~D., \& Dmitruk, P. 2010,
  \bibinfo{title}{Hall-magnetohydrodynamic small-scale dynamos,} Physical
  Review E, 82, 036406, \dodoi{10.1103/PhysRevE.82.036406}

\bibitem[{A. Halder {et~al.}(2023)Halder, Banerjee, Chatterjee, \&
  Sharma}]{halderContributionHallTerm2023}
Halder, A., Banerjee, S., Chatterjee, A.~G., \& Sharma, M.~K. 2023,
  \bibinfo{title}{On the contribution of the hall term in small-scale
  magnetohydrodynamic dynamo,} Physical Review Fluids, 8, 053701,
  \dodoi{10.1103/PhysRevFluids.8.053701}

\bibitem[{A. Halder {et~al.}(2026)Halder, Banerjee, Mininni, \&
  Sharma}]{halderLocalNonlocalEnergy2026}
Halder, A., Banerjee, S., Mininni, P.~D., \& Sharma, M.~K. 2026,
  \bibinfo{title}{On Local and Non-Local Energy Transfers in Hall
  Magnetohydrodynamic Turbulence,} Journal of Plasma Physics, 92, E121,
  \dodoi{10.1017/S0022377826102141}

\bibitem[{K. Iwasaki \& K. Tomida(2025)Iwasaki \&
  Tomida}]{iwasakiComparativeAnalysisHall2025}
Iwasaki, K., \& Tomida, K. 2025, \bibinfo{title}{Comparative analysis of hall
  effect implementations in hall magnetohydrodynamics,} The Astrophysical
  Journal, 984, 50, \dodoi{10.3847/1538-4357/adc2f7}

\bibitem[{D.~T. Jeng {et~al.}(1966)Jeng, Foerster, Haaland, \&
  Meecham}]{jengStatisticalInitialvalueProblem1966}
Jeng, D.~T., Foerster, R., Haaland, S., \& Meecham, W.~C. 1966,
  \bibinfo{title}{Statistical Initial-Value Problem for Burgers' Model Equation
  of Turbulence,} Physics of Fluids, 9, 2114, \dodoi{10.1063/1.1761581}

\bibitem[{A.~P.
  Kazantsev(1968)Kazantsev}]{kazantsevEnhancementMagneticField1968}
Kazantsev, A.~P. 1968, \bibinfo{title}{Enhancement of a magnetic field by a
  conducting fluid,} Soviet Physics JETP, 26, 1031

\bibitem[{N. Kriel {et~al.}(2025)Kriel, Beattie, Federrath, Krumholz, \&
  Hew}]{krielFundamentalMHDScales2025}
Kriel, N., Beattie, J.~R., Federrath, C., Krumholz, M.~R., \& Hew, J. K.~J.
  2025, \bibinfo{title}{Fundamental {MHD} scales – {II}. {The} kinematic
  phase of the supersonic small-scale dynamo,} Monthly Notices of the Royal
  Astronomical Society, 537, 2602, \dodoi{10.1093/mnras/staf188}

\bibitem[{N. Kriel {et~al.}(2022)Kriel, Beattie, Seta, \&
  Federrath}]{krielFundamentalScalesKinematic2022}
Kriel, N., Beattie, J.~R., Seta, A., \& Federrath, C. 2022,
  \bibinfo{title}{Fundamental scales in the kinematic phase of the turbulent
  dynamo,} Monthly Notices of the Royal Astronomical Society, 513, 2457,
  \dodoi{10.1093/mnras/stac969}

\bibitem[{G. Lesur {et~al.}(2014)Lesur, Kunz, \&
  Fromang}]{lesurThanatologyProtoplanetaryDiscs2014}
Lesur, G., Kunz, M.~W., \& Fromang, S. 2014, \bibinfo{title}{Thanatology in
  Protoplanetary Discs: {{The}} Combined Influence of Ohmic, Hall, and
  Ambipolar Diffusion on Dead Zones⋆,} Astronomy \& Astrophysics, 566, A56,
  \dodoi{10.1051/0004-6361/201423660}

\bibitem[{M. Lingam \& A. Bhattacharjee(2016)Lingam \&
  Bhattacharjee}]{lingamHallCurrentEffects2016}
Lingam, M., \& Bhattacharjee, A. 2016, \bibinfo{title}{Hall current effects in
  mean-field dynamo theory,} The Astrophysical Journal, 829, 51,
  \dodoi{10.3847/0004-637X/829/1/51}

\bibitem[{D. Manzini {et~al.}(2022)Manzini, Sahraoui, Califano, \&
  Ferrand}]{manziniLocalEnergyTransfer2022a}
Manzini, D., Sahraoui, F., Califano, F., \& Ferrand, R. 2022,
  \bibinfo{title}{Local Energy Transfer and Dissipation in Incompressible Hall
  Magnetohydrodynamic Turbulence: {{The}} Coarse-Graining Approach,} Physical
  Review E, 106, 035202, \dodoi{10.1103/PhysRevE.106.035202}

\bibitem[{P. Marchand {et~al.}(2019)Marchand, Tomida, Commerçon, \&
  Chabrier}]{marchandImpactHallEffect2019}
Marchand, P., Tomida, K., Commerçon, B., \& Chabrier, G. 2019,
  \bibinfo{title}{Impact of the Hall Effect in Star Formation, Improving the
  Angular Momentum Conservation,} Astronomy \& Astrophysics, 631, A66,
  \dodoi{10.1051/0004-6361/201936215}

\bibitem[{P.~D. Mininni {et~al.}(2007)Mininni, Alexakis, \&
  Pouquet}]{mininniEnergyTransferHallMHD2007}
Mininni, P.~D., Alexakis, A., \& Pouquet, A. 2007, \bibinfo{title}{Energy
  transfer in hall-{MHD} turbulence: {Cascades}, backscatter, and dynamo
  action,} Journal of Plasma Physics, 73, 377,
  \dodoi{10.1017/S0022377806004624}

\bibitem[{P.~D. Mininni {et~al.}(2003)Mininni, Gomez, \&
  Mahajan}]{mininniDynamoActionMagnetohydrodynamics2003}
Mininni, P.~D., Gomez, D.~O., \& Mahajan, S.~M. 2003, \bibinfo{title}{Dynamo
  action in magnetohydrodynamics and hall‐magnetohydrodynamics,} The
  Astrophysical Journal, 587, 472, \dodoi{10.1086/368181}

\bibitem[{P.~D. Mininni {et~al.}(2005)Mininni, Gomez, \&
  Mahajan}]{mininniDirectSimulationsHelical2005}
Mininni, P.~D., Gomez, D.~O., \& Mahajan, S.~M. 2005, \bibinfo{title}{Direct
  simulations of helical hall‐{MHD} turbulence and dynamo action,} The
  Astrophysical Journal, 619, 1019, \dodoi{10.1086/426534}

\bibitem[{H. Miura(2024)Miura}]{miuraFormationFineStructures2024}
Miura, H. 2024, \bibinfo{title}{Formation of fine structures in incompressible
  hall magnetohydrodynamic turbulence simulations,} Plasma, 7, 793,
  \dodoi{10.3390/plasma7040042}

\bibitem[{R. Monchaux {et~al.}(2007)Monchaux, Berhanu, Bourgoin, Moulin, Odier,
  Pinton, Volk, Fauve, Mordant, Pétrélis, Chiffaudel, Daviaud, Dubrulle,
  Gasquet, Marié, \& Ravelet}]{monchauxGenerationMagneticField2007}
Monchaux, R., Berhanu, M., Bourgoin, M., {et~al.} 2007,
  \bibinfo{title}{Generation of a {Magnetic} {Field} by {Dynamo} {Action} in a
  {Turbulent} {Flow} of {Liquid} {Sodium},} Physical Review Letters, 98,
  044502, \dodoi{10.1103/PhysRevLett.98.044502}

\bibitem[{A.~U. Nagdeo {et~al.}(2026)Nagdeo, Sur, \&
  Vaidya}]{nagdeoFluctuationDynamosSupersonic2026}
Nagdeo, A.~U., Sur, S., \& Vaidya, B. 2026, \bibinfo{title}{Fluctuation dynamos
  in supersonic turbulence at pm ≳ 1,} The Astrophysical Journal, 998, 218,
  \dodoi{10.3847/1538-4357/ae33bb}

\bibitem[{A. Rigby {et~al.}(2018)Rigby, Katz, Bott, White, Tzeferacos, Lamb,
  Froula, \& Gregori}]{rigbyImplementationFaradayRotation2018}
Rigby, A., Katz, J., Bott, A. F.~A., {et~al.} 2018,
  \bibinfo{title}{Implementation of a Faraday Rotation Diagnostic at the
  {{OMEGA}} Laser Facility,} High Power Laser Science and Engineering, 6, e49,
  \dodoi{10.1017/hpl.2018.42}

\bibitem[{J.~D. Sadler {et~al.}(2021)Sadler, Li, \&
  Flippo}]{sadlerParameterSpaceMagnetization2021}
Sadler, J.~D., Li, H., \& Flippo, K.~A. 2021, \bibinfo{title}{Parameter space
  for magnetization effects in high-energy-density plasmas,} Matter and
  Radiation at Extremes, 6, 065902, \dodoi{10.1063/5.0057087}

\bibitem[{A.~A. Schekochihin {et~al.}(2002)Schekochihin, Boldyrev, \&
  Kulsrud}]{schekochihinSpectraGrowthRates2002}
Schekochihin, A.~A., Boldyrev, S.~A., \& Kulsrud, R.~M. 2002,
  \bibinfo{title}{Spectra and {Growth} {Rates} of {Fluctuating} {Magnetic}
  {Fields} in the {Kinematic} {Dynamo} {Theory} with {Large} {Magnetic}
  {Prandtl} {Numbers},} The Astrophysical Journal, 567, 828,
  \dodoi{10.1086/338697}

\bibitem[{A.~A. Schekochihin {et~al.}(2004)Schekochihin, Cowley, Taylor,
  Hammett, Maron, \& McWilliams}]{schekochihinSaturatedStateNonlinear2004}
Schekochihin, A.~A., Cowley, S.~C., Taylor, S.~F., {et~al.} 2004,
  \bibinfo{title}{Saturated {State} of the {Nonlinear} {Small}-{Scale}
  {Dynamo},} Physical Review Letters, 92, 084504,
  \dodoi{10.1103/PhysRevLett.92.084504}

\bibitem[{A.~A. Schekochihin {et~al.}(2007)Schekochihin, Iskakov, Cowley,
  McWilliams, Proctor, \& Yousef}]{schekochihinFluctuationDynamoTurbulent2007}
Schekochihin, A.~A., Iskakov, A.~B., Cowley, S.~C., {et~al.} 2007,
  \bibinfo{title}{Fluctuation dynamo and turbulent induction at low magnetic
  {Prandtl} numbers,} New Journal of Physics, 9, 300,
  \dodoi{10.1088/1367-2630/9/8/300}

\bibitem[{A. Seta {et~al.}(2020)Seta, Bushby, Shukurov, \&
  Wood}]{setaSaturationMechanismFluctuation2020a}
Seta, A., Bushby, P.~J., Shukurov, A., \& Wood, T.~S. 2020,
  \bibinfo{title}{Saturation mechanism of the fluctuation dynamo at {Pr} {M}
  ≥ 1,} Physical Review Fluids, 5, 043702,
  \dodoi{10.1103/PhysRevFluids.5.043702}

\bibitem[{A. Seta \& C. Federrath(2020)Seta \&
  Federrath}]{setaSeedMagneticFields2020}
Seta, A., \& Federrath, C. 2020, \bibinfo{title}{Seed magnetic fields in
  turbulent small-scale dynamos,} Monthly Notices of the Royal Astronomical
  Society, 499, 2076, \dodoi{10.1093/mnras/staa2978}

\bibitem[{A. Seta \& C. Federrath(2021)Seta \&
  Federrath}]{setaSaturationMechanismFluctuation2021}
Seta, A., \& Federrath, C. 2021, \bibinfo{title}{Saturation mechanism of the
  fluctuation dynamo in supersonic turbulent plasmas,} Physical Review Fluids,
  6, 103701, \dodoi{10.1103/PhysRevFluids.6.103701}

\bibitem[{J.~M. Stone {et~al.}(2008)Stone, Gardiner, Teuben, Hawley, \&
  Simon}]{stoneAthenaNewCode2008}
Stone, J.~M., Gardiner, T.~A., Teuben, P., Hawley, J.~F., \& Simon, J.~B. 2008,
  \bibinfo{title}{Athena: {{A}} New Code for Astrophysical {{MHD}},} The
  Astrophysical Journal Supplement Series, 178, 137, \dodoi{10.1086/588755}

\bibitem[{J.~M. Stone {et~al.}(2020)Stone, Tomida, White, \&
  Felker}]{stoneAthenaAdaptiveMesh2020}
Stone, J.~M., Tomida, K., White, C.~J., \& Felker, K.~G. 2020,
  \bibinfo{title}{The Athena++ Adaptive Mesh Refinement Framework: {{Design}}
  and Magnetohydrodynamic Solvers,} The Astrophysical Journal Supplement
  Series, 249, 4, \dodoi{10.3847/1538-4365/ab929b}

\bibitem[{P. Tzeferacos {et~al.}(2018)Tzeferacos, Rigby, Bott, Bell, Bingham,
  Casner, Cattaneo, Churazov, Emig, Fiuza, Forest, Foster, Graziani, Katz,
  Koenig, Li, Meinecke, Petrasso, Park, Remington, Ross, Ryu, Ryutov, White,
  Reville, Miniati, Schekochihin, Lamb, Froula, \&
  Gregori}]{tzeferacosLaboratoryEvidenceDynamo2018}
Tzeferacos, P., Rigby, A., Bott, A. F.~A., {et~al.} 2018,
  \bibinfo{title}{Laboratory evidence of dynamo amplification of magnetic
  fields in a turbulent plasma,} Nature Communications, 9, 591,
  \dodoi{10.1038/s41467-018-02953-2}

\bibitem[{M.~K.
  Verma(2004)Verma}]{vermaStatisticalTheoryMagnetohydrodynamic2004}
Verma, M.~K. 2004, \bibinfo{title}{Statistical theory of magnetohydrodynamic
  turbulence: {Recent} results,} Physics Reports, 401, 229,
  \dodoi{10.1016/j.physrep.2004.07.007}

\bibitem[{J. Warnecke {et~al.}(2023)Warnecke, Korpi-Lagg, Gent, \&
  Rheinhardt}]{warneckeNumericalEvidenceSmallscale2023a}
Warnecke, J., Korpi-Lagg, M.~J., Gent, F.~A., \& Rheinhardt, M. 2023,
  \bibinfo{title}{Numerical evidence for a small-scale dynamo approaching solar
  magnetic prandtl numbers,} Nature Astronomy, 7, 662,
  \dodoi{10.1038/s41550-023-01975-1}

\bibitem[{Y. Yang {et~al.}(2016)Yang, Shi, Wan, Matthaeus, \&
  Chen}]{yangEnergyCascadeIts2016}
Yang, Y., Shi, Y., Wan, M., Matthaeus, W.~H., \& Chen, S. 2016,
  \bibinfo{title}{Energy cascade and its locality in compressible
  magnetohydrodynamic turbulence,} Physical Review E, 93, 061102,
  \dodoi{10.1103/PhysRevE.93.061102}

\bibitem[{Y. Yang {et~al.}(2017)Yang, Matthaeus, Parashar, Haggerty,
  Roytershteyn, Daughton, Wan, Shi, \& Chen}]{yangEnergyTransferPressure2017a}
Yang, Y., Matthaeus, W.~H., Parashar, T.~N., {et~al.} 2017,
  \bibinfo{title}{Energy transfer, pressure tensor, and heating of kinetic
  plasma,} Physics of Plasmas, 24, 072306, \dodoi{10.1063/1.4990421}

\bibitem[{B. Zeng {et~al.}(2026)Zeng, Tian, Yang, Chen, Li, Xu, Zhao, Zhang, \&
  Ma}]{zengScaleDecompositionEnergy2026}
Zeng, B., Tian, L., Yang, X., {et~al.} 2026, \bibinfo{title}{Scale
  decomposition of energy transfer in laser-driven magnetic turbulent dynamo,}
  Physics of Fluids, 38, 075150, \dodoi{10.1063/5.0330681}

\bibitem[{Z.~H. Zhao {et~al.}(2021)Zhao, Xie, Lei, Jiao, Zhou, Zhou, Zhu, He,
  \& Qiao}]{zhaoOnsetInverseMagnetic2021a}
Zhao, Z.~H., Xie, Y., Lei, Z., {et~al.} 2021, \bibinfo{title}{Onset of inverse
  magnetic energy transfer in collisionless turbulent plasmas,} Physical Review
  E, 104, 025204, \dodoi{10.1103/PhysRevE.104.025204}

\end{thebibliography}
\bibliographystyle{aasjournalv7}



\end{document}